\documentclass{aa}
\usepackage[varg]{txfonts}
\usepackage{graphicx,textcomp}
\usepackage{booktabs}
\usepackage{tablefootnote}

\usepackage[breaklinks=true, colorlinks=true, linkcolor=blue, citecolor=blue]{hyperref}
\usepackage{url}
\usepackage{float}
\usepackage{threeparttable}
\usepackage{stfloats}
\usepackage{multirow}

\usepackage{rotating}

\usepackage[all]{hypcap}
\usepackage[capitalise]{cleveref}
\usepackage[separate-uncertainty]{siunitx}
\usepackage{natbib}
\bibpunct{(}{)}{;}{a}{}{,} 
\usepackage{txfonts}
\usepackage{xcolor}
\usepackage{ulem}
\usepackage{textcomp}

\usepackage{graphicx}
\usepackage{txfonts}
\usepackage{lipsum}
\usepackage{subcaption}         
\usepackage{lscape}            
\usepackage{placeins}
\usepackage{needspace} 

\newcommand{\rfive}{$R_{500}$}
\newcommand{\rtwo}{$R_{200}$}

\newcommand{\clone}{J023218.3-442048}
\newcommand{\cltwo}{J064529.1-541334}
\newcommand{\clthree}{J043817.8-541917}
\newcommand{\clfour}{J063846.8-535831}
\newcommand{\clfive}{J062849.0-414333}
\newcommand{\clsix}{J202321.6-553524}

\newcommand{\tcitet}[1]{{\edef\tmpkey{\detokenize{#1}}\expandafter\citet\expandafter{\tmpkey}}}
\newcommand{\tcitep}[1]{{\edef\tmpkey{\detokenize{#1}}\expandafter\citep\expandafter{\tmpkey}}}
\begin{document}
\defcitealias{2019A&A...621A..41G}{G19}
\newcommand{\tcitetalias}[1]{\citetalias{\detokenize{#1}}}

\let\unit\si

   \title{Probing Galaxy Cluster Outskirts with eROSITA, \textit{Planck}, and SPT}

   \subtitle{Thermodynamic profiles out to $R_{200}$}

\author{Alpish~Srivastava\inst{1,2}\fnmsep\corrauth{alpish.srivastava@roma2.infn.it}
   \and Federico~De~Luca\inst{1,2}\email{federico.deluca@roma2.infn.it}
   \and Pasquale~Mazzotta\inst{1,2}\email{pasquale.mazzotta@roma2.infn.it}
   \and Herv\'e~Bourdin\inst{1,2}\email{herve.bourdin@roma2.infn.it}
   \and Iacopo~Bartalucci\inst{1,2}\email{iacopo.bartalucci@uniroma2.it}
   \and Thomas~H.~Reiprich\inst{3,4}\email{reiprich@astro.uni-bonn.de}
   \and Angie~Veronica\inst{3,4}\email{averonica@astro.uni-bonn.de}
   \and Ang~Liu\inst{5}\email{liuang@bnu.edu.cn}
   \and Y.~Emre~Bahar\inst{6}\email{emre.bahar@inaf.it}
   \and Vittorio~Ghirardini\inst{6}\email{vittorio.ghirardini@inaf.it}
   \and Jeremy~Sanders\inst{7}\email{jsanders@mpe.mpg.de}
   \and Esra~Bulbul\inst{7}\email{ebulbul@mpe.mpg.de}
   \and Miriam~E.~Ramos-Ceja\inst{7}\email{mramos@mpe.mpg.de}
}
\authorrunning{A. Srivastava et al.}
\titlerunning{Probing galaxy cluster outskirts with eROSITA, \textit{Planck}, and SPT}

\institute{
  Dipartimento di Fisica, Universit\`a degli Studi di Roma ``Tor Vergata'', Via della Ricerca Scientifica 1, 00133 Roma, Italy
  \and INFN, Sezione di Roma 2, Via della Ricerca Scientifica 1, 00133 Roma, Italy
  \and Argelander-Institut f\"ur Astronomie (AIfA), Universit\"at Bonn, Auf dem H\"ugel 71, 53121 Bonn, Germany
  \and Cluster of Excellence DYNAVERSE, AIfA, Universit\"at Bonn, Auf dem H\"ugel 71, 53121 Bonn, Germany
  \and School of Physics and Astronomy, Beijing Normal University, Beijing 100875, China
  \and INAF -- Osservatorio di Astrofisica e Scienza dello Spazio di Bologna, Via Piero Gobetti 93/3, 40129 Bologna, Italy
  \and Max-Planck-Institut f\"ur extraterrestrische Physik, Gie\ss enbachstra\ss e 1, 85748 Garching, Germany
}

   \date{Received \today}

\abstract
  {Galaxy cluster thermodynamics offer unique insights into the culmination of hierarchical structure formation. However, the low X-ray surface brightness and background-dominated regions beyond \rfive\ severely limit robust X-ray spectroscopic temperature measurements. In this study, we adopt an alternative approach and reconstruct the thermodynamic profiles of the intracluster medium (ICM), such as temperature and entropy, out to \rtwo\ directly from X-ray density and Sunyaev--Zel'dovich (SZ) pressure profiles. We extract density profiles from the first eROSITA all-sky survey (eRASS:1) data in the 0.2--2.3\,\unit{keV} band, and pressure profiles from \textit{Planck} (100, 143, and 353\,GHz) and South Pole Telescope (SPT; 95 and 150\,GHz) SZ observations for a sample of six clusters at $0.16\leq z\leq0.42$. The pressure profiles are reconstructed through a joint \textit{Planck}--SPT analysis that incorporates relativistic corrections to the classical thermal SZ spectrum using a moment expansion over the cluster temperature profile. The relativistically corrected pressure profiles differ from the classical ones by 2--20\%, with the classical profiles yielding flatter temperature profiles in the outskirts. Our projected temperature profiles agree to within 9\% with average observed and simulated profiles out to 0.9\rfive, and to within 8\% with hydrodynamical simulations between \rfive\ and \rtwo. The entropy profiles follow the self-similar relation $K(r)\propto r^{1.1}$ from 0.7\rfive\ out to \rtwo\ and show no significant signs of flattening beyond \rfive. This indicates that, at the sensitivity of our data, the ICM outskirts are consistent with purely gravitational expectations. Our relativistically corrected joint X-ray–SZ hydrostatic masses are closer to the weak-lensing calibrated eRASS:1 and SPT-SZ masses and $\approx$14\% higher than PSZ2. Overall, the eROSITA--\textit{Planck}--SPT combination robustly reconstructs the thermodynamic and mass structure of the ICM out to \rtwo\ without relying on X-ray spectroscopic temperature profiles.}
 
   \keywords{galaxies: clusters: general -- galaxies: clusters: intracluster medium -- cosmology: observations -- X-rays: galaxies: clusters} 

   \maketitle
\nolinenumbers

\section{Introduction}
\label{sec:intro}
Galaxy clusters are the end points of large-scale structure formation in the Universe. They are the largest gravitationally bound and virialized objects that form through the growth and collapse of density perturbations originating in the early Universe. Their intracluster medium (ICM) is the largest hydrodynamical laboratory, which is observable in X-rays \citep[e.g.,][]{1972ApJ...173L..99G,1976A&A....49..137C,1988xrec.book.....S,1998MNRAS.298..416P,2004MNRAS.354...10M,2006ApJ...640..691V,2019A&A...621A..41G} and in the millimeter regime via the Sunyaev–Zel’dovich (SZ) effect \citep[e.g.,][]{1972CoASP...4..173S,1999PhR...310...97B,2010A&A...517A..92A,opi23}. The cores of these clusters have been studied extensively owing to their high surface brightness in both X-ray and SZ. Based on the thermodynamic nature of these cores, they are commonly classified as cool-core (CC) and non-cool-core (NCC) clusters \citep[e.g.,][]{2010A&A...513A..37H}. On the other hand, cluster outskirts (regions beyond \rfive\footnote{$R_{\Delta}$ is defined as the radius within which the mean enclosed mass density is $\Delta$ times the critical density of the Universe, $\rho_{\mathrm{c}}(z)$, such that the enclosed mass is $M_{\Delta} = \frac{4\pi}{3}\,\Delta\,\rho_{\mathrm{c}}(z)\,R_{\Delta}^{3}$.}) remain relatively unexplored, with exploratory work done only in the past decade or so using X-rays \citep[e.g.,][]{2015Natur.528..105E,reiprichfila,2022A&A...661A..46V}. The characterization of cluster outskirts is critical for achieving a comprehensive understanding of the ICM and the effects of hierarchical structure formation on it \citep[for reviews on cluster outskirts see][]{2013SSRv..177..195R, 2019SSRv..215....7W}. In addition, robust cluster mass estimation relies on a detailed understanding of physical processes in the outskirts and the evaluation of related systematics in order to use galaxy clusters as cosmological probes \citep[e.g.,][]{2012ARA&A..50..353K,2019SSRv..215...25P}. \\
\indent
The growth of clusters through mergers and accretion from the surrounding large-scale structure imprints several observable effects on their outskirts, such as multitemperature ICM structure \citep{2015MNRAS.450.2261M}, departures from hydrostatic equilibrium \citep{2007ApJ...668....1N}, the transition between thermal and nonthermal pressure \citep{2020MNRAS.495..864A}, entropy flattening \citep{2013A&A...551A..22E}, and gas clumping \citep{2015MNRAS.447.2198E}. However, detailed thermodynamic studies of the ICM in these regions are challenging due to a number of observational limitations. In X-rays specifically, the emissivity is proportional to the square of gas density and declines quickly beyond the core. The foreground and background emission also increasingly dominate the source surface brightness in the outskirts, resulting in a low signal-to-noise ratio (S/N). Additionally, for clusters with large angular extents that exceed the field of view (FoV) of X-ray telescopes such as \textit{XMM-Newton} and \textit{Chandra}, a large number of pointed observations are required in order to fully observe the outskirts. Recently, joint X-ray and SZ analyses have provided a complementary approach to tackle some of these limitations \citep[e.g.,][]{2010A&A...519A..29B,2013A&A...551A..22E,2019A&A...621A..41G,2021MNRAS.504.1062W,opi23,2024A&A...688A..76M,2026A&A...707A..32D}. As the Compton parameter $y$ scales linearly with gas pressure and is independent of redshift (Sect.~\ref{sec:pressprofrecon}), millimetric instruments can probe the ICM beyond \rfive\ even for high-redshift clusters, where X-ray surface brightness suffers from $(1+z)^{-4}$ cosmological dimming. Conversely, the few-arcsecond angular resolution of X-ray instruments provides detailed observations of the ICM in the cluster core. \\
\indent
Previously, the \textit{XMM-Newton} Cluster Outskirts Project (X-COP; \citealt{2017AN....338..293E}) combined \textit{XMM-Newton} and \textit{Planck} SZ data for a sample of 12 massive clusters at low redshift ($z\in [0.04,0.1]$) to study the thermodynamic structure of the ICM out to \rtwo\ \citep[hereafter \citetalias{2019A&A...621A..41G}]{2019A&A...621A..41G}. More recently, the Cluster HEritage project with \textit{XMM-Newton}: Mass Assembly and Thermodynamics at the Endpoint of structure formation \citep[CHEX-MATE;][]{2021A&A...650A.104C} aims to extend this to a sample of 118 clusters out to $z<0.6$. However, their thermodynamic results are limited out to \rfive\ so far \citep[e.g.,][]{2024A&A...686A..68R,2024A&A...691A.340R}. While these projects have significantly advanced our understanding of cluster thermodynamics, extending these measurements to the outskirts for a large cluster sample spanning a broad redshift range remains challenging. This is because independent X-ray spectroscopic temperature measurements have traditionally been a critical component of such joint analyses. In practice, these temperature estimates require a rigorous modeling of the cosmic X-ray background (CXB), the particle induced background (PIB), and the Galactic X-ray foreground components \citep[e.g.,][]{sri26}. In addition, common limitations such as fitting a single-temperature plasma model to a multitemperature ICM \citep[e.g.,][]{2000MNRAS.311..176B,2004MNRAS.354...10M} and the degeneracy of the Fe-L shell complex with the background in the low surface brightness regime \citep{2021A&A...646A..92G} limit the robustness of spectroscopic temperature profiles in the outskirts. To circumvent these limitations, \citet{2013A&A...551A..22E} performed a spectroscopy-free analysis by combining ROSAT gas density profiles with \textit{Planck} SZ pressure profiles to derive thermodynamic quantities out to \rtwo. They showed that this approach recovers the gas temperature within $\sim$10\% of the X-ray spectroscopic value.\\
\indent
In this pilot analysis, we build on the spectroscopy-free approach and apply it to data from eROSITA, \textit{Planck}, and the South Pole Telescope (SPT). The large effective area of eROSITA, which is comparable to that of \textit{XMM-Newton} in the soft X-ray band, together with its lower PIB level \citep{erosita}, make it an ideal instrument for this study. Furthermore, the joint SZ analyses of \citet{opi23}, \citet{2023A&A...678A.197M} and \citet{2024A&A...688A..76M} have demonstrated the ability of \textit{Planck} and SPT to reconstruct robust ICM pressure profiles across a wide range of cluster mass and redshift. Therefore, the combination of these three instruments is particularly well suited to extend the spectroscopy-free thermodynamic reconstruction to a large sample of clusters with varying angular extents and redshift. \\
\indent
This paper is structured in the following manner. In Sect.~\ref{sec:sample}, we describe our cluster sample. In Sect.~\ref{sec:datareduc}, we outline the data reduction procedure for eROSITA, \textit{Planck}, and SPT. In Sect.~\ref{sec:methods}, we outline our density and pressure profile reconstruction methods. In Sect.~\ref{sec:results}, we present our results and discuss them. Finally, in Sect.~\ref{sec:conclusion}, we provide a brief summary and our conclusions. Throughout this work, we assume a flat $\Lambda$CDM cosmology with $\Omega_\mathrm{m}$ = 0.3,  $\Omega_\mathrm{\Lambda}$ = 0.7, and $H_0$ = 70\,\unit{km.s^{-1}.Mpc^{-1}}. All error bars and profile uncertainties are at the 68.3\% confidence interval. For simplicity, we calculated all \rtwo\ values using the conversion \rtwo\,$=$\,\rfive/0.65 of \citet{2013SSRv..177..195R}, which assumes a Navarro-Frenk-White \citep[NFW;][]{1997ApJ...490..493N} mass profile with a fixed concentration of $c = 4$. We note that the actual \rtwo\ of all the clusters, as derived from our mass profiles, is smaller than the value obtained with this approximation.


\section{Galaxy cluster sample}
\label{sec:sample}
We selected a parent sample of $\sim$50 clusters at $z \lesssim 0.42$ from the first SRG/eROSITA All-Sky Survey cluster catalog \citep[eRASS:1;][]{2024A&A...685A.106B}, requiring a counterpart in both the second \textit{Planck} SZ catalog \citep[PSZ2;][]{2016A&A...594A..27P} and the SPT-SZ catalog \citep{2015ApJS..216...27B}, as given by the eRASS:1 catalog cross-matches. The upper redshift limit ensures that each cluster is resolved into at least three radial bins in the \textit{Planck} SZ profile, given its $\sim$\ang{;5} beam \citep{2020A&A...641A...3P}. For this pilot study, we selected six clusters from the parent sample: the five with the highest SPT S/N in $z \in [0.15, 0.30]$ (most populated redshift range of the parent sample) and the highest-redshift cluster, to test the pipeline out to $z \sim 0.4$. Among these five, we replaced the Bullet cluster, due to its highly disturbed X-ray morphology, with the next-highest S/N cluster. The properties of our sample clusters are listed in \cref{tab:sample}.

\begin{table*}
\centering
\caption{Properties of the cluster sample.}
\label{tab:sample}
\begin{tabular}{lcccccccc}
\hline\hline
eRASS:1 ID & SPT ID & $z$ & RA & Dec &\rfive& $\langle T_\mathrm{e}\rangle$& S/N$_{\rm SPT}$ & S/N$_{\rm \textit{Planck}}$ \\
        &     &            & (J2000) & (J2000) &[arcmin]& [keV] &  \\
\hline
\object{1eRASS J023218.3-442048} & SPT-CLJ0232-4421 & 0.292 & $\ang[angle-symbol-over-decimal]{38.0763}$ & $\ang[angle-symbol-over-decimal]{-44.3469}$ &5.45& $7.03^{(a)}$ &23.96 & 12.98 \\
\object{1eRASS J064529.1-541334} & SPT-CLJ0645-5413 & 0.163 & $\ang[angle-symbol-over-decimal]{101.3717}$ & $\ang[angle-symbol-over-decimal]{-54.2262}$ &8.19&8.33 &18.32 & 21.67 \\
\object{1eRASS J043817.8-541917} & SPT-CLJ0438-5419 & 0.422 & $\ang[angle-symbol-over-decimal]{69.5732}$ & $\ang[angle-symbol-over-decimal]{-54.3225}$ & 3.88 & 7.06&22.90& 12.70 \\
\object{1eRASS J063846.8-535831} & SPT-CLJ0638-5358 & 0.226 & $\ang[angle-symbol-over-decimal]{99.6971}$ &  $\ang[angle-symbol-over-decimal]{-53.9749}$ &6.44&7.24& 22.69 & 12.76 \\
\object{1eRASS J062849.0-414333} & SPT-CLJ0628-4143 & 0.178 & $\ang[angle-symbol-over-decimal]{97.2045}$ &  $\ang[angle-symbol-over-decimal]{-41.7252}$ &7.23&5.05& 13.89 & 6.37 \\
\object{1eRASS J202321.6-553524} & SPT-CLJ2023-5535 & 0.231 & $\ang[angle-symbol-over-decimal]{305.8379}$ &  $\ang[angle-symbol-over-decimal]{-55.5902}$ &5.89& $10.93^{(a)}$ &13.63 & 9.32 \\

\hline
\end{tabular}
\tablefoot{eRASS:1 IDs, $z$, \rfive, and $\langle T_\mathrm{e}\rangle$ are from \citet{2024A&A...685A.106B}. S/N$_{\rm SPT}$ and S/N$_{\rm \textit{Planck}}$ are from \citet{2015ApJS..216...27B} and \citet{2016A&A...594A..27P},
respectively. The RA and Dec correspond to the X-ray peaks (see Appendix~\ref{app:profiles}). $^{(a)}$ Average temperatures for clusters without a reported value in the eRASS:1 catalog are taken from \citet{2019ApJ...871...50B}.}
\end{table*}

\section{Data reduction}
\label{sec:datareduc}
\subsection{eROSITA}
\label{sec:erodatareduc}
For the eROSITA analysis, we used up to four eRASS:1 sky tiles\footnote{The entire eRASS sky is divided into 4700 \href{https://erosita.mpe.mpg.de/dr1/AllSkySurveyData_dr1/}{sky tiles} of size $\ang[angle-symbol-over-decimal]{3.6}\times \ang[angle-symbol-over-decimal]{3.6}$.} per cluster such that the images include the 6\rtwo\ of the clusters. We used the eROSITA Science Analysis Software \citep[eSASS;][]{esass} version \texttt{eSASS4DR1} with the data processing version c010 and HEASoft\footnote{\href{https://heasarc.gsfc.nasa.gov/docs/software/heasoft/}{https://heasarc.gsfc.nasa.gov/docs/software/heasoft/}} version 6.27. In this work, we adopted the standard naming convention for the eROSITA telescope modules (TMs), i.e., TM1+2+3+4+6~=~TM8 (TMs with on-chip filters), TM5+7~=~TM9 (TMs without on-chip filters), and TM8+9~=~TM0. We also note that, due to the lack of on-chip filters, the low-energy TM9 observations ($\lesssim$0.8\thinspace\unit{keV}) might be severely affected by an optical light leak issue \citep[][]{erosita} and are therefore removed from our analysis. For the data reduction, we followed the procedure described in \citet{reiprichfila}, \citet{2025A&A...694A.168V} and \citet{sri26}, which we summarize in brief here. We used the eSASS task \texttt{evtool} with the arguments \texttt{pattern=15} to include single, double, triple, and quadruple patterns and \texttt{flag=0xe00fff30} to remove bad pixels and strongly vignetted corners of the CCDs. We then performed soft proton flare (SPF) filtering by initially applying the original good time intervals (GTIs) using the \texttt{evtool} argument \texttt{gti="GTI"} and then applying a $3\sigma$ threshold to the light curves extracted in the hard band 5--10\,keV for each sky tile using the \texttt{flaregti} task. These GTIs are applied to their respective event lists using a second run of \texttt{evtool} with the argument \texttt{gti="FLAREGTI"}. We then created the X-ray images in the 0.2--2.3\,keV and 0.8--2.3\,keV bands for TM8 and TM9, respectively, with a pixel size of \ang{;;4}. For simplicity, we will refer to the soft band as 0.2--2.3\,keV hereafter.\\
\indent
To estimate and subtract the PIB \citep[e.g.,][]{fwc,yeungfwc}, we followed the procedure described in \citet{reiprichfila}. We measured the ratio of the filter-wheel-closed (FWC) counts in the 0.2--2.3\,keV band and the hard band 6.7--9.0\,keV, and multiplied it by the hard band counts in the observation. This gives us the estimated PIB counts in the 0.2--2.3\,keV band. We multiplied these counts by a normalized and unvignetted exposure map generated using the \texttt{expmap} task to produce the TM0 PIB map. \\
\indent
We further corrected for the variation in the total hydrogen column density ($N_\mathrm{H,tot}$) along the line of sight following the method described in \citet{2025A&A...694A.168V} and \citet{sri26}. First, we combined the cut and reprojected $N_\text{HI}$ HI4PI map \citep{HI4PI} and a molecular hydrogen ($N_{\text{H}_{2}}$) map obtained from the Swift\footnote{\href{https://www.swift.ac.uk/analysis/nhtot/}{https://www.swift.ac.uk/analysis/nhtot/}} tool following the expression:
\begin{equation}
    \label{eq:willy}
    N_\mathrm{H,tot}=N_\mathrm{HI}+2N_\mathrm{H_2}
\end{equation}
from \cite{2013willy}. We then sampled a distribution of $N_\mathrm{H,tot}$ values from the map and simulated a spectrum for each of those values in XSPEC \citep{xspec} version 12.11.0 using the \texttt{fakeit} command. The model used for the simulation is 
\begin{equation}
    \label{eq:sim_model}
    \texttt{apec}_{\texttt{LHB}} + \texttt{TBabs}* (\texttt{apec}_{\texttt{MWH}} + \texttt{powerlaw}),
\end{equation}
where $\texttt{apec}_{\texttt{LHB}}$ and $\texttt{apec}_{\texttt{MWH}}$ are the thermal emission models \citep[see][for more details on the \texttt{apec} model]{apec} for the local hot bubble (LHB) and the Milky Way halo (MWH), respectively, with redshift and metallicity fixed to 0 and 1\,$Z_\odot$. The \texttt{powerlaw} component describes the hard X-ray emission from unresolved active galactic nuclei (AGN), and \texttt{TBabs} \citep{tbabs} accounts for Galactic photoelectric absorption. We adopted the solar abundances of \citet{asplund}. The remaining parameter values, taken from \citet{hannah}, are listed in \cref{tab:sim_params}. The simulations for TM8 and TM9 are performed using their respective response files. These simulations yield a count rate corresponding to each $N_\mathrm{H,tot}$ value and their ratio with the count rate corresponding to the median $N_\mathrm{H,tot}$ within \rtwo\ yields the correction factor maps for both TM8 and TM9. These maps are multiplied by their respective exposure maps and then combined following Eq.~(3) of \citet{reiprichfila} to create the $N_\mathrm{H,tot}$ corrected TM0 exposure map. The variation in the correction factors of TM8 and TM9 is 1.2--7.9\% and 0.3--3\% over the full FoV, but only $\lesssim$1\% within $R_{200}$. The fully corrected eROSITA images are obtained by subtracting the TM0 PIB image from the TM0 counts image and then dividing the resulting image by the $N_\mathrm{H,tot}$ corrected TM0 exposure map. These images are shown in \cref{fig:xrayimg}.

\subsection{\textit{Planck}} 
\label{sec:planckdr}
For the \textit{Planck} data analysis, we used the full 30-month mission data from the \textit{Planck} High Frequency Instrument (HFI) and followed the data reduction procedure from \citet{hb17}, \citet{opi23}, and \citet{2026A&A...707A..32D}. The HFI all-sky maps (nominal frequencies: 100, 143, 217, 353, 545, 857\,GHz) are projected onto smaller patches of $\ang{17}\times\ang{17}$ in the equatorial projection using the \texttt{GNOMVIEW} tool of HEALPix\footnote{\href{https://healpix.sourceforge.io/index.php}{https://healpix.sourceforge.io/index.php}}. The projected images are centered on the X-ray peaks mentioned in \cref{tab:sample} and have the size $1024\times 1024$ pixels and resolution \ang{;1}/pixel. All point sources detected in the PCCS2 and PCCS2E catalogs are masked from the images \citep{2016A&A...594A..26P}. We applied a third-order B-spline high-pass filtering with a width of \ang{1} to filter instrumental offsets and large-scale cosmic microwave background (CMB) and Galactic thermal dust (GTD) anisotropies. We then modeled the background and foreground contributions from CMB, GTD, and the cluster thermal dust emission (CTD) following the component separation method from \citet{hb17}.\\
\indent
We modeled the GTD spatial template using the 857\,GHz HFI map. We denoised the map using an isotropic undecimated wavelet transform \citep{2007ITIP...16..297S} with a $3\sigma$ thresholding on the coefficients. We then modeled the spectral energy distribution (SED) of GTD as a two temperature ($T_1$ and $T_2$) gray body emission \citep{2015ApJ...798...88M}:
\begin{equation}
    \label{eq:gtd}
    s_\mathrm{GTD} (\nu) = \left[ \frac{f_1q_1}{q_2} \left(\frac{\nu}{\nu_0}\right)^{\beta_\mathrm{d,1}} B_{\nu}(T_1) + (1-f_1)\left( \frac{\nu}{\nu_0}\right)^{\beta_\mathrm{d,2}} B_{\nu}(T_2) \right],
\end{equation}
where $\nu_0=3000$ GHz, $f_1$ is the cold component fraction, $q_1$ and $q_2$ are the ratios of far infrared emission to optical absorption with $q_1/q_2 =8.22$, $B_{\nu}$ is the Planck function, and $\beta_\mathrm{d,1}=1.63$ and $\beta_\mathrm{d,2}=2.82$ are the power law indices \citep{2015ApJ...798...88M}. The warm dust temperature $T_2$ is taken per pixel from the \textit{Planck} two-component dust map of \citet{2015ApJ...798...88M}, projected onto the same grid as the HFI maps, and $T_1$ is derived from $T_2$ following Eq.~(14) of \citet{1999ApJ...524..867F}. Furthermore, the 857\,GHz channel also includes the emission from CTD and we created its spatial template following the procedure in \citet{2016A&A...594A..23P}. We used an NFW profile ($\rho_\mathrm{NFW}$) with $c_{500} = 1$ to model the CTD radial distribution. Furthermore, we modeled the SED of the CTD as a modified black body with a fixed spectral index ($\beta_\mathrm{d,CTD}=1.5$) and $T_\mathrm{CTD}=(1+z)^{-1}24.2$\,\unit{K} \citep{2016A&A...596A.104P}. The CTD intensity is given by the following expression:
\begin{equation}
    I_\mathrm{CTD} (\nu) =\tau_\mathrm{CTD}\Delta s_\mathrm{CTD}(\nu)\;\int \rho_\mathrm{NFW}(r)\;\mathrm{d}l\;,
\end{equation}
\begin{equation*}
    \Delta s_\mathrm{CTD} (\nu) =\left[\frac{s_\mathrm{CTD}(\nu)}{s_\mathrm{CTD,857\;GHz}} - \frac{s_\mathrm{GTD}(\nu)}{s_\mathrm{GTD,857\;GHz}} \right],
\end{equation*}
\begin{equation*}
    s_\mathrm{CTD}=\nu^{\beta_\mathrm{d,CTD}} B_{\nu}(T_\mathrm{CTD}),
\end{equation*}
where $\tau_\mathrm{CTD}$ is the dimensionless normalization factor of $I_\mathrm{CTD}$. We further modeled the CMB template as a black body using the 217\,GHz wavelet denoised map subtracted by the GTD template. Both the GTD and CMB templates are rescaled to all the HFI bands and are jointly fitted to the data in an annular region around the clusters that is sufficiently far (8--12\rfive) to not be contaminated by their signal. During the fit, the CMB and GTD normalizations, and $f_1$ are kept free. After the fit, these scaled and normalized templates are subtracted from the HFI maps to obtain the SZ signals with the CTD residuals included ($I_\mathrm{SZ+CTD}^\mathrm{HFI}$).
\subsection{SPT}
\label{sec:sptdr}
Similar to the \textit{Planck} HFI maps, we projected the public SPT maps (nominal frequencies: 95, 150, 220\,GHz) onto smaller maps of size $1024\times1024$ pixels with a pixel scale of \ang[angle-symbol-over-decimal]{;0.5}, centered on the X-ray peaks listed in \cref{tab:sample}. The SPT maps were then processed following the methodology of \citet{opi23} and \citet{2024A&A...688A..76M}, who applied a linear combination (LC) algorithm to remove the CMB signal and isolate the SZ signal. First, point sources were masked in all maps, and the 217\,GHz \textit{Planck} HFI map was reprojected to the same pixel scale of \ang[angle-symbol-over-decimal]{;0.5}. All maps were then converted to the effective frequency response of the 150\,GHz SPT channel. The 217\,GHz \textit{Planck} map was used to reconstruct the CMB signal because the SPT 220\,GHz channel is dominated by instrumental noise. Second, each SPT map was decomposed into low-pass and high-pass filtered components, allowing the complementary spatial information from the \textit{Planck} and SPT data, with different angular resolutions, to be optimally combined. The LC weights are computed over a $\ang{1} \times \ang{1}$ region centered on the X-ray peak in all maps. The weights are chosen to minimize the map variance while simultaneously preserving the frequency-independent CMB component and to null the nonrelativistic SZ component. Assuming a linear mixture model, the observed data can be expressed as a linear combination of the different sky components:
\begin{equation}
\mathbf{F} = \left(\mathbf{A}^{\mathsf{T}}\mathbf{C}^{-1}\mathbf{A}\right)^{-1}\mathbf{A}^{\mathsf{T}}\mathbf{C}^{-1},
\end{equation}
where $\mathbf{C}$ is the data covariance matrix between the $N_{\rm chan}$ channels
and $\mathbf{A}$ is the $N_{\rm chan}\times 2$ matrix that describes
the CMB emission and the SZ signal at each frequency. The two rows of $\mathbf{F}$
are the weight vectors for the CMB and SZ components, each with unit response to its
own component and zero response to the other. Finally, the large- and small-scale
CMB components were recombined and rescaled to the effective frequency of each SPT
channel. The resulting CMB templates were then subtracted from the corresponding SPT
maps to produce cleaned maps with the SZ signal (Fig.~\ref{fig:szmaps}).\\

\section{Methodology}
\label{sec:methods}
\subsection{X-ray}
\label{sec:sb}
\subsubsection{Density profile reconstruction}
\label{sec:densityrecons}
Our X-ray analysis pipeline consists of two main components. The first is responsible for the extraction of the surface brightness profiles (Appendix~\ref{app:profiles}), while the second performs forward modeling of an analytical 3D gas density model. Analytically, the X-ray surface brightness\footnote{In units of \si{counts.sr^{-1}.s^{-1}} (converted to \si{counts.arcmin^{-2}.s^{-1}} for the fits); $\Lambda$ is therefore in counts s$^{-1}$ cm$^{5}$, as it includes the instrument response.} depends on gas density as:
\begin{equation}
\label{eq:sbtodens}
    S_\mathrm{X}(R)=\frac{1}{4\pi(1+z)^3}\int [n_\mathrm{p}n_\mathrm{e}](r)\;\Lambda(k_\mathrm{B}T_\mathrm{e},Z)\; \mathrm{d}l,
\end{equation}
where $R$ is the 2D projected radius, $n_\mathrm{p}$ and $n_\mathrm{e}$ are the proton and electron number densities, respectively, and $\Lambda(k_\mathrm{B}T_\mathrm{e},Z)$ is the X-ray cooling function that depends on electron temperature ($k_\mathrm{B}T_\mathrm{e}$) and metallicity ($Z$). For the functional model of $n_\mathrm{e}$, we used a modified \citet{2006ApJ...640..691V} model from \citetalias{2019A&A...621A..41G}:
\begin{equation}
\label{eq:ghirarmod}
    n_\mathrm{e}^2(x)=n_\mathrm{0}^2 \frac{(x/r_\mathrm{c})^{-\alpha}}{(1+x^2/r_\mathrm{c}^2)^{3\beta_\mathrm{n} -\alpha/2}}\frac{1}{(1+x^{\gamma_\mathrm{n}}/r_\mathrm{s}^{\gamma_\mathrm{n}})^{\epsilon/\gamma_\mathrm{n}}},
\end{equation}
where $x = r/R_{500}$, $n_0$ is the normalization, $r_{\rm c}$ is the core radius, $\alpha$ describes the slope of the inner cusp, $\beta_\mathrm{n}$ controls the profile slope beyond $r_{\rm c}$, $r_{\rm s}$ denotes the radius at which the profile undergoes an additional steepening, and $\epsilon$ characterizes the slope of this outer steepening. Following \citet{2006ApJ...640..691V}, the parameter $\gamma_\mathrm{n}$ is fixed to 3. Furthermore, we converted $n_\mathrm{e}^2$ to $n_\mathrm{p}n_\mathrm{e}$ using \mbox{$n_\mathrm{e}/n_\mathrm{p} = 1.17$}, assuming a metallicity of $0.3\,Z_\odot$ and the solar abundances of \citet{asplund}.\\
\indent
To project \cref{eq:ghirarmod} along the line of sight,  we computed the corresponding $\Lambda(k_\mathrm{B}T_\mathrm{e},Z)$ in the 0.2--2.3\,keV band using the normalization of the \texttt{apec} model:
\begin{equation}
\label{eq:apecnorm}
K=\frac{10^{-14}}{4\pi D_\mathrm{A}^2(1+z)^2}
\int n_\mathrm{p} n_\mathrm{e}\; \mathrm{d}V,
\end{equation}
where $D_\mathrm{A}$ is the angular diameter distance to the cluster. We modeled the cluster emission in XSPEC using an absorbed $\texttt{apec}$ model of unit normalization, with $N_\mathrm{H}$ set to the median $N_\mathrm{H,tot}$ within \rtwo, and $k_\mathrm{B}T_\mathrm{e}$ and $z$ fixed to the values listed in \cref{tab:sample}. The metallicity was fixed to $0.3\,Z_\odot$. From the resulting model count rate, $C_1$, we computed $\Lambda(k_\mathrm{B}T_\mathrm{e},Z) = 10^{-14}(1+z)\,C_1$, where the factor $(1+z)$ accounts for the different powers of $(1+z)$ in Eqs.~(\ref{eq:sbtodens}) and (\ref{eq:apecnorm}). This $\Lambda$ was then used in Eq.~(\ref{eq:sbtodens}) to convert the emission measure model (Eq.~\ref{eq:ghirarmod}) into the predicted surface brightness model. The point spread function (PSF) correction was applied assuming the analytical eROSITA PSF model from \citet[Appendix A]{2023A&A...670A.156C}, using which, a PSF mixing matrix ($\mathbf{M}$) was calculated following the method from \citet{2020OJAp....3E..12E}. The predicted profile was then fitted to the extracted surface brightness profile in 0.2--2.3\,keV band using a Gaussian likelihood:
\begin{equation}
\label{eq:likelihood}
\ln \mathcal{L}_\mathrm{X}(\boldsymbol{\theta}_\mathrm{X})
\propto
-\frac{1}{2}
\left[S_\mathrm{X}^\mathrm{obs}
-
\mathbf{M}\,S_\mathrm{X}^\mathrm{mod}(\boldsymbol{\theta}_\mathrm{n})
\right]^{\!\top}
\mathbf{C}_\mathrm{X}^{-1}
\left[S_\mathrm{X}^\mathrm{obs}
-
\mathbf{M}\,S_\mathrm{X}^\mathrm{mod}(\boldsymbol{\theta}_\mathrm{n})
\right],
\end{equation}
where $S_{\mathrm{X}}^{\mathrm{obs}}$ and $S_{\mathrm{X}}^{\mathrm{mod}}$ denote the observed and model surface brightness, respectively,  $\mathbf{C_X}$ is the corresponding covariance matrix constructed from the errors on the observed surface brightness profile, and $\boldsymbol{\theta}_\mathrm{n}=[\log_{10}n_0,\,\log_{10}r_\mathrm{c},\,\alpha,\,\beta_\mathrm{n},\,\log_{10}r_\mathrm{s},\,\epsilon,\,\mathrm{CXB}]$ is the free parameter vector for \cref{eq:sbtodens}. The radial binning was chosen such that every bin contains $\gtrsim$30 counts to ensure the Gaussian approximation to the Poisson likelihood remains valid \citep{1979ApJ...228..939C}. Within our forward-modeling framework, the cluster model (Eq.~\ref{eq:ghirarmod}) is fitted to the surface brightness profile out to \rtwo, while the CXB is included as an additional constant component in \(S_{\mathrm{X}}^{\mathrm{mod}}\) and constrained by the background surface brightness between 5--8\rfive. Both components are fitted simultaneously to minimize biases arising from improper CXB modeling and subtraction. We adopted uniform priors for all parameters in $\boldsymbol{\theta}_\mathrm{n}$ as:
$\log_{10}(n_0/\mathrm{cm^{-3}}) \in [-5,\,0]$,
$\log_{10}(r_{\rm c}/R_{500}) \in [-4,\,-0.097]$,
$\alpha \in [0,\,5]$,
$\beta_{\rm n} \in [0,\,5]$,
$\log_{10}(r_{\rm s}/R_{500}) \in [-0.523,\,0.301]$,
$\epsilon \in [0,\,5]$,
and $\log_{10}(\mathrm{CXB}/\mathrm{counts\,s^{-1}\,arcmin^{-2}}) \in [-6,\,-2]$. We then performed an iterative maximum likelihood optimization (Appendix~\ref{app:mloptimize}) to obtain the best model configuration and an initial estimate of its optimum parameters. This step is necessary because models of the type presented in
\citetalias{2019A&A...621A..41G}, and more generally in \citet{2006ApJ...640..691V}, are suited to higher angular resolution instruments such as \textit{XMM-Newton} and are not necessarily well optimized for eROSITA. The optimum model and its parameters were then used to initialize the Cobaya Markov Chain Monte Carlo (MCMC) sampler \citep{2021JCAP...05..057T}. The posterior parameter distributions thus obtained were subsequently propagated through \cref{eq:ghirarmod} sample-by-sample to derive the 3D electron density profile and its associated uncertainties. To account for systematic uncertainties related to the fitted CXB level, we varied the lower limit of the background region between 3 and 6\rfive\ and the cluster fitting region between \rfive\ and \rtwo, for the chosen model configuration. This procedure changed the density profiles at \rtwo\ by 0.2--5\% across the sample, and the resulting variation is propagated into our density profile uncertainties as a function of radius. An example of the resulting surface brightness fit is shown in \cref{fig:fit_examples} (left panel).

\subsection{Millimeter}
\subsubsection{Pressure profile reconstruction}
\label{sec:pressprofrecon}
The amplitude of the classical thermal SZ (cSZ) signal ($I_\mathrm{SZ}$) is proportional to the Compton parameter $y$ \citep{1972CoASP...4..173S,2019SSRv..215...17M} and is given by the expression:
\begin{equation}
    I_\mathrm{SZ} (X) =y \cdot Y_0(X)=y[X\,\mathrm{coth}(X/2)-4],
\end{equation}
\begin{equation}
    \label{eq:yformula}
    y=\int \frac{k_\mathrm{B}T_\mathrm{e}}{m_\mathrm{e}c^2}\,\mathrm{d}\tau=\frac{\sigma_\mathrm{T}}{m_\mathrm{e}c^2}\int n_\mathrm{e}k_\mathrm{B}T_\mathrm{e}\;\mathrm{d}l=\frac{\sigma_\mathrm{T}}{m_\mathrm{e}c^2}\int P_\mathrm{e}\;\mathrm{d}l,
\end{equation}
where $X=h\nu/k_\mathrm{B}T_\mathrm{CMB}$ is the dimensionless frequency, $Y_0$ describes the spectral shape of the cSZ effect \citep{1957JETP....4..730K}, $h$ and $k_\mathrm{B}$ are the Planck and Boltzmann constants, respectively, $\sigma_\mathrm{T}$ is the Thomson cross section, $\tau$ is the line of sight optical depth, and $m_\mathrm{e}$ and $P_\mathrm{e}$ are the electron mass and pressure, respectively. We modeled the radial distribution of $P_\mathrm{e}$ using an analytical gNFW profile \citep{2007ApJ...668....1N}:
\begin{equation}
    \label{eq:nagai}
    \frac{P_\mathrm{e}(r)}{P_\mathrm{500}}=\frac{P_0}{(r/r_\mathrm{s})^\gamma [1+(r/r_\mathrm{s})^{\alpha_\mathrm{P}}]^{(\beta_\mathrm{P}-\gamma)/\alpha_\mathrm{P}}},
\end{equation}
where $r_\mathrm{s}=R_{500}/c_{500}$ is the relative scale of the profile in terms of \rfive, $c_{500}$ is the concentration parameter, $\alpha_\mathrm{P}$, $\beta_\mathrm{P}$, and $\gamma$ are the intermediate, outer, and inner slopes, respectively, and $P_0$ is the normalization of the profile. We used the definition of $P_{500}$ from \citet{2010A&A...517A..92A}:
\begin{equation}
    P_{500}=1.65\times10^{-3}E(z)^{8/3}\left[ \frac{M_{500}}{3\times10^{14}\,M_\odot}\right]^{2/3} \mathrm{keV}\;\mathrm{cm}^{-3},
\end{equation}
where $E(z)=\sqrt{\Omega_\mathrm{m}(1+z)^3+\Omega_\mathrm{\Lambda}}$. To estimate the parameters of \cref{eq:nagai}, we employed the following likelihood:
\begin{equation}
\label{eq:szlikelihood}
\ln\mathcal{L}_\mathrm{SZ}(\boldsymbol{\theta}_\mathrm{P})
\propto
-\frac{1}{2}
\left[
S_\mathrm{SZ}^\mathrm{obs}
-
S_\mathrm{SZ}^\mathrm{mod}(\boldsymbol{\theta}_\mathrm{P})
\right]^{\!\top}
\mathbf{C}_\mathrm{SZ}^{-1}
\left[
S_\mathrm{SZ}^\mathrm{obs}
-
S_\mathrm{SZ}^\mathrm{mod}(\boldsymbol{\theta}_\mathrm{P})
\right],
\end{equation}
where $\boldsymbol{\theta}_\mathrm{P}=[P_0,\ \beta_\mathrm{P},\ \gamma]$ is the free parameter vector for \cref{eq:nagai} and $S_\mathrm{SZ}^\mathrm{mod}$ is the convolved 2D model template. The covariance matrix $\mathbf{C}_\mathrm{SZ}$ is computed following the procedure described in Appendix~\ref{app:szprofiles}. The parameters $c_{500}=1.18$ and $\alpha_\mathrm{P}=1.05$ were fixed to the universal pressure profile values of \citet{2010A&A...517A..92A}, and we adopted uniform priors for the remaining free parameters: $P_0 \in [0,60]$, $\beta_\mathrm{P} \in [0,20]$, and $\gamma \in [0,5]$. The $S_\mathrm{SZ}^\mathrm{mod}$ is given as: 
\begin{equation}
    \label{eq:szmodel}
    S_\mathrm{SZ}^\mathrm{mod}(\nu,\boldsymbol{\theta}_\mathrm{P}) = \mathbf{B}_\nu\!\left[s_\mathrm{SZ,c}(\nu)\,\frac{\sigma_\mathrm{T}}{m_\mathrm{e}c^2}\int P_\mathrm{e}(r)\,\mathrm{d}l\right],
\end{equation}
where $\mathbf{B}_\nu$ denotes the channel-dependent beam convolution and radial binning operator. For \textit{Planck}, the template is convolved with a Gaussian beam of the appropriate channel FWHM, and the resulting map is further processed with the same wavelet high-pass filter applied to the HFI maps (Sect.~\ref{sec:planckdr}). For SPT, the template is instead convolved directly with the channel-dependent SPT transfer function. Furthermore, $s_\mathrm{SZ,c}$ is the classical frequency scaling coefficient and is derived as:
\begin{equation}
    \label{eq:scal}
    s_\mathrm{SZ,c}=\int \mathrm{d}\nu \,R_\mathrm{c}(\nu)\left[X\,\frac{e^X+1}{e^X-1}-4\right],
\end{equation}
where $R_\mathrm{c}(\nu)$ is the channel spectral response for \textit{Planck} \citep{2016A&A...596A.104P} or SPT \citep{2018ApJS..239...10C}. 
In a preliminary fit, prior to the joint sampling, we fitted \cref{eq:nagai} to the residual CTD included HFI maps obtained from the procedure in Sect.~\ref{sec:planckdr} in order to estimate the normalization for the CTD template. Following this, we obtained the cluster SZ signal:
\begin{equation}
    I_\mathrm{SZ}^\mathrm{HFI}(\nu)=I_\mathrm{SZ+CTD}^\mathrm{HFI}(\nu)-I_\mathrm{CTD}(\nu).
\end{equation}
The resulting CTD-subtracted HFI and SPT SZ maps (Fig.~\ref{fig:szmaps}) were subsequently used to reconstruct the pressure profile. Similar to the X-ray density profiles, an initial maximum likelihood optimization was first performed to obtain an estimate of the ideal parameters of \cref{eq:nagai}. These parameters were subsequently used to initialize the MCMC sampler to infer the posterior distribution of the pressure profile under the assumption of a nonrelativistic cSZ spectrum.
\subsubsection{Relativistic SZ correction}
In this work, we further extend the joint cSZ \textit{Planck}--SPT profile reconstruction \citep{opi23,2024A&A...688A..76M} described in Sect.~\ref{sec:pressprofrecon} to include relativistic corrections. Even for low ICM temperatures, relativistic effects modify the cSZ spectrum by redistributing power toward higher frequencies \citep[e.g.,][]{1995ARA&A..33..541R,2018MNRAS.476.3360E}. This produces measurable changes in the inferred pressure profiles \citep{2026A&A...707A..32D}. To account for these effects, we replaced the cSZ frequency dependence with its relativistic counterpart. For a nonisothermal ICM, the relativistically corrected cSZ (rSZ) signal amplitude is:
\begin{equation}
    I_\mathrm{rSZ}(X,\theta_\mathrm{e})
    =
    y(n_\mathrm{e},\theta_\mathrm{e})\cdot g(X,\bar{\theta}_\mathrm{e}, \sigma_\mathrm{e}^2,\gamma_\mathrm{e},\kappa_\mathrm{e}),
\end{equation}
where $\theta_\mathrm{e}=P_\mathrm{e}/(n_\mathrm{e}m_\mathrm{e}c^2)$ is the dimensionless gas temperature distribution, and $\bar{\theta}_\mathrm{e}$, $\sigma_\mathrm{e}^2$, $\gamma_\mathrm{e}$, $\kappa_\mathrm{e}$ are the mean, variance, skewness, and kurtosis, respectively, of $\theta_\mathrm{e}$ along the line of sight. The relativistic spectral function $g(X,\bar{\theta}_\mathrm{e}, \sigma_\mathrm{e}^2,\gamma_\mathrm{e},\kappa_\mathrm{e})$ was computed using \texttt{SZpack}\footnote{\href{https://github.com/CMBSPEC/SZpack}{https://github.com/CMBSPEC/SZpack}} \citep{2012MNRAS.426..510C,2013MNRAS.430.3054C,2022MNRAS.512.5153L,2024JCAP...07..040L}. The relativistically corrected model is therefore:
\begin{equation}
S_\mathrm{rSZ}^{\rm mod}(\nu,\boldsymbol{\theta}_\mathrm{P})
=
\mathbf{B}_\nu
\left[
s_\mathrm{SZ,r}(\nu,\theta_\mathrm{e})
\frac{\sigma_\mathrm{T}}{m_\mathrm{e}c^2}
\int P_\mathrm{e}(r)\,\mathrm{d}l
\right],
\end{equation}
where $s_\mathrm{SZ,r}$ denotes the relativistic frequency scaling obtained from \texttt{SZpack} after accounting for the instrumental spectral response. We determine $s_\mathrm{SZ,r}$ through an iterative maximum-likelihood procedure. We initially computed $\theta_\mathrm{e}$ from the extracted density and cSZ pressure profiles, which was then used to obtain an initial $s_\mathrm{SZ,r}$. Using this, we performed a maximum-likelihood fit to reconstruct the pressure profile, which was subsequently used to update $\theta_\mathrm{e}$ and hence $s_\mathrm{SZ,r}$. This procedure was repeated until the relative change in the likelihood value between successive iterations was <$0.01\%$. The final rSZ pressure profiles are then reconstructed using the same procedure described in Sect.~\ref{sec:pressprofrecon} with $s_\mathrm{SZ,r}$ fixed to its converged value3 . An example of the resulting SZ fit is shown in \cref{fig:fit_examples} (right panel).

\section{Results and discussion}
\label{sec:results}
\subsection{Thermodynamic profiles}
\subsubsection{Density}
\label{sec:densityprof}
\begin{figure*}[h]
    \centering
    \includegraphics[width=0.49\linewidth]{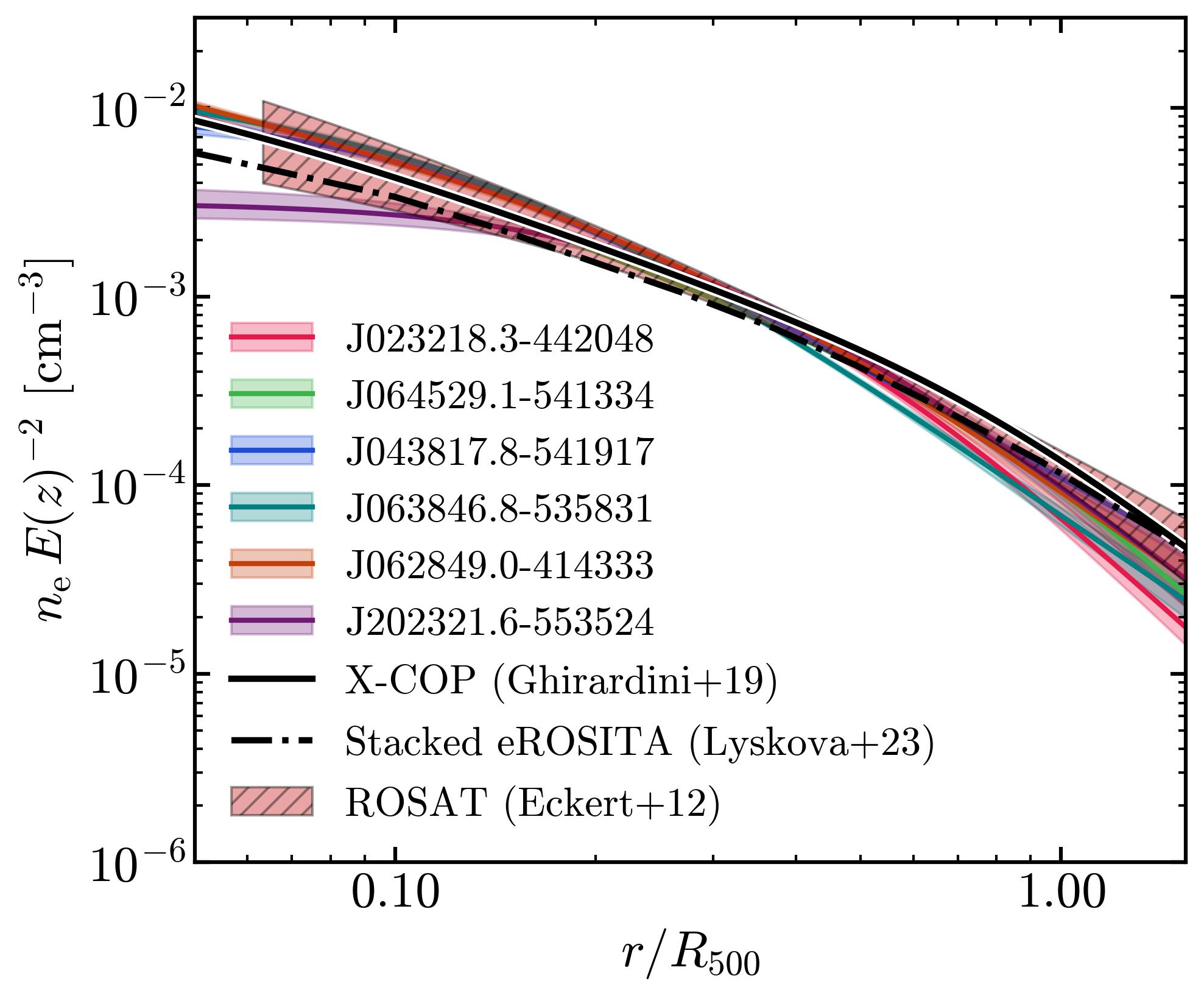}
    \includegraphics[width=0.49\linewidth]{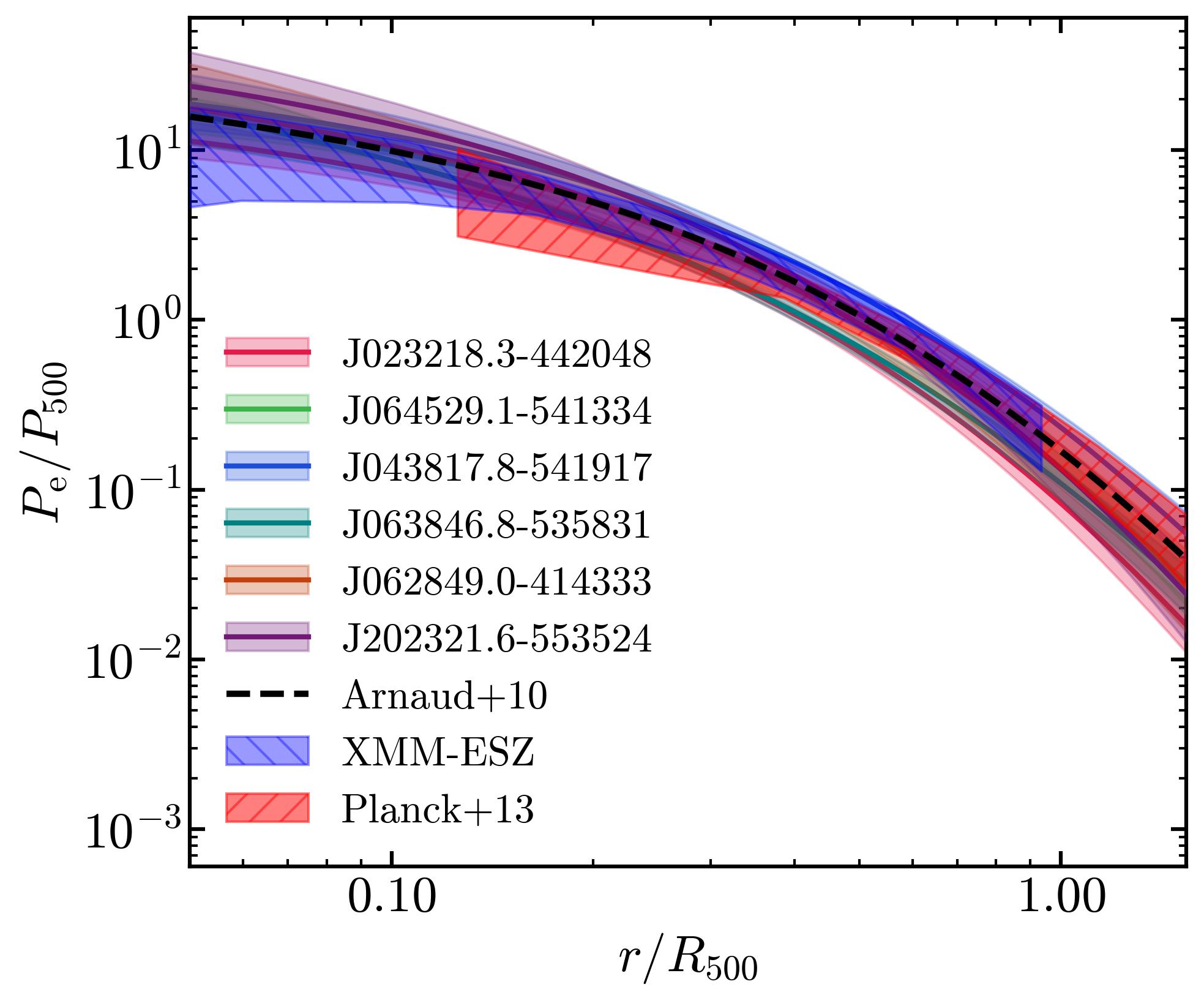}
    \caption{\textit{Left panel}: Scaled eROSITA gas density profiles for all six clusters in our sample. The black solid line shows the average X-COP density profile from \citetalias{2019A&A...621A..41G}, and the dot-dashed line shows the stacked eROSITA density profile from \citet{2023MNRAS.525..898L}. The red hatched region indicates the scatter of the average ROSAT profile from \citet{2012A&A...541A..57E}. \textit{Right panel}: Joint \textit{Planck}--SPT rSZ pressure profiles, scaled by the corresponding cluster $P_{500}$. The black dashed line shows the universal pressure profile of \citet{2010A&A...517A..92A}, and the blue and red hatched regions represent the scatter around the average \textit{XMM-Newton} and \textit{Planck} pressure profiles of the XMM-ESZ sample from \citet{2013A&A...550A.131P}, respectively. In both panels, the colored solid lines denote the median posterior profiles, while the shaded region represents their uncertainties.}
    \label{fig:scaledprofs}
\end{figure*}
In \cref{fig:scaledprofs} (left panel), we present the self-similarly scaled gas density profiles reconstructed from the eROSITA surface brightness analysis in the 0.2--2.3\,keV energy band (Sect.~\ref{sec:sb}). Here and in the following sections, all profiles are scaled by the $R_{500}$, $M_{500}$, and corresponding self-similar quantities derived from our hydrostatic mass profiles (Sect.~\ref{sec:massprof}), including their uncertainties. The profiles are shown over the radial range 0.03--1\rtwo\ (0.05--1.54\rfive), where the per-bin source-to-PIB count ratio is $\geq$20\% for all the clusters (Appendix~\ref{app:src2bkg}). The lower radial limit of the profiles is also comparable to half the eROSITA PSF HEW. In the radial range 0.2--1.54\rfive, the profiles closely follow a self-similar radial trend with the cluster-to-cluster scatter being smallest within 0.2--0.6\rfive\ and gradually increasing radially outward. Out of the six clusters in our sample, \clsix\ exhibits the characteristic flattening of the density profile within 0.2\rfive\ observed in NCC clusters. In \cref{fig:scaledprofs} (left panel), we further compare our reconstructed density profiles with the average X-COP profile of \citetalias{2019A&A...621A..41G}, the density profile derived using the stacked eROSITA image of \citet{2023MNRAS.525..898L}, and the average ROSAT density profile of \citet{2012A&A...541A..57E}. Our density profiles and their uncertainties are in good agreement with the X-COP profile over the entire radial range, lying within their reported intrinsic scatter of $\approx$18--22\% in 0.3--0.8\rfive\ and $\approx$22--32\% beyond \rfive. We find similar agreement with the stacked eROSITA and ROSAT density profiles out to \rtwo. In the radial range \rfive--\rtwo, the average logarithmic slope of our profiles is $-2.57\pm0.37$, which is consistent within the uncertainties with the slopes of $-2.47$ for X-COP \citepalias{2019A&A...621A..41G}, $-2.20$ for the stacked eROSITA profile \citep{2023MNRAS.525..898L}, and $-2.32\pm0.38$ from ROSAT \citep{2012A&A...541A..57E}.\\
\indent
In \cref{tab:density_fitparams}, we list the median, along with the 16th and 84th percentiles, of the posterior distributions of the parameters of \cref{eq:ghirarmod}. The density profiles of all six clusters provide a good fit to their respective surface brightness profiles with $\chi_\mathrm{red}^2$ values in the range 0.8--1.1. Overall, our fitted parameters are consistent with the parameter values reported in \citet{2006ApJ...640..691V} and \citetalias{2019A&A...621A..41G} within their uncertainties. For our cluster sample, the parameter $\beta_\mathrm{n}$ varies within the range 0.38--0.92, while $r_\mathrm{c}$ ranges between $\approx$0.02 and 0.3\rfive. In our fits, only two clusters (\clfour\ and \clfive) preferred a free $\alpha$ parameter, with values of $\alpha=0.78\pm0.44$ and $1.71\substack{+0.41\\-0.20}$, respectively. Similarly, the steepening of the profile at large radii, described by $r_\mathrm{s}$, was preferred only by \clone\ and \cltwo, with $r_\mathrm{s}$ values of 0.5 and 0.8\rfive, respectively. Consequently, the model of \cref{eq:ghirarmod}, which was originally simplified for \textit{XMM-Newton} data in \citetalias{2019A&A...621A..41G}, must be simplified further to fit these eROSITA profiles, with all clusters requiring fewer free parameters than the full model allows. \\
\indent
In our analysis, the robustness of the derived thermodynamic quantities depends directly on the reliability of our density profiles. To test this, we independently obtained \textit{XMM-Newton} density profiles of \clone, \cltwo, and \clthree\ using the method of \citet{2026A&A...707A..32D}. These three clusters are part of the CHEX-MATE sample and therefore have high-quality \textit{XMM-Newton} data available. However, as mentioned in Sect.~\ref{sec:intro}, these \textit{XMM-Newton} profiles are limited to \rfive. Nevertheless, they allow us to assess systematic differences arising from the different density extraction methods. In \cref{fig:xmmcomparison}, we compare these profiles and note that our eROSITA profiles are in good agreement with the \textit{XMM-Newton} profiles out to \rfive\ and are able to extend them out to \rtwo. At \rfive, the two profiles differ by $\leq$0.5$\sigma$ for all three clusters, and their logarithmic slopes agree to within 10\%. The maximum deviations between the profiles ($\approx$10\% within 0.8\rfive) are observed only for the highest-redshift cluster in our sample, \clthree, and arise mainly from the different analytical models used. Even so, they remain within the expected eROSITA--\textit{XMM-Newton} flux cross-calibration uncertainty \citep[$\sim$5--10\% in $n_\mathrm{e}$;][]{2022A&A...663A.171W,2026MNRAS.553g1968P}. This indicates that our PSF correction and background treatment are robust. More importantly, this agreement demonstrates the reliability of our eROSITA profiles even for higher-redshift clusters, where surface brightness dimming substantially reduces the S/N.

\subsubsection{Pressure}
\label{sec:pressprof}
In \cref{fig:scaledprofs} (right panel), we present our joint \textit{Planck}--SPT rSZ pressure profiles for all six clusters in our sample. From \cref{tab:pressure_fitparams}, we note that $P_0$ and $\beta_\mathrm{P}$ range from 3.84--12.50 and from 4.92--6.36, respectively. On the other hand, $\gamma$ consistently piles up on its lower bound and gives values $\lesssim$0.6, which is consistent with other joint \textit{Planck}--SPT analyses \citep{opi23,2024A&A...688A..76M}. Only \clfour\ has a weakly constrained $\gamma=0.73\substack{+0.34\\-0.46}$. All our fits describe the data well and exhibit $\chi_\mathrm{red}^2\approx1$. We also compare our scaled rSZ pressure profiles with the universal pressure profile of \citet{2010A&A...517A..92A}, derived from a combination of X-ray observations and hydrodynamical simulations, and with the average \textit{XMM-Newton} and cSZ \textit{Planck} pressure profiles of the Early Release SZ sample \citep[XMM-ESZ;][]{2011A&A...536A...8P} from \citet{2013A&A...550A.131P}. The scatter of our profiles with respect to the universal profile is the smallest within 0.6\rfive\ and then grows gradually out to 1.54\rfive. This general growth in scatter in the outskirts is consistent with the trend reported by \citet{2023ApJ...944..221S}. Our profiles are also consistent with the scatter around the average \textit{XMM-Newton} and \textit{Planck} pressure profiles of the XMM-ESZ sample \citep{2013A&A...550A.131P}, but steeper starting from $\approx$0.5\rfive. We compared the logarithmic slopes of \citet{2010A&A...517A..92A} and the cSZ \citet{2013A&A...550A.131P} pressure profiles to the average logarithmic slope of our rSZ pressure profiles. Between 0.5--1\rfive, the logarithmic slopes of the \citet{2010A&A...517A..92A} and \citet{2013A&A...550A.131P} profiles are shallower than the average slope of our rSZ profiles by 7\% and 12.6\%, respectively. Beyond \rfive, the slope difference with the \citet{2010A&A...517A..92A} profile remains at 7\%, while the \citet{2013A&A...550A.131P} slope difference becomes 15.6\%. This is likely because the reference profiles are either derived from a combination of X-ray data and simulations or account only for the cSZ effect.\\
\indent
To quantify the effect of the relativistic correction, we present a comparison between our joint \textit{Planck}--SPT cSZ and rSZ pressure profiles for the six clusters in our sample in \cref{fig:cSZrSZpressureprofiles}. The ratio panels in \cref{fig:cSZrSZpressureprofiles} show that the rSZ profiles of all clusters have a higher normalization than the cSZ profiles (\cref{tab:pressure_fitparams}). All rSZ profiles except \clfive\ steepen relative to the cSZ profiles beyond $\approx$0.8\rfive\ by 1--6\%. The application of the relativistic correction to the cSZ spectrum modifies the individual pressure profiles by 2--20\% across the entire radial range. This is a substantial variation and has to be taken into account considering that our sample includes clusters with $\langle T_\mathrm{e}\rangle>5\ \unit{keV}$. If this correction is neglected, it will bias the derived temperature, entropy, and mass profiles in the outskirts. From \cref{tab:pressure_fitparams}, we report the average percentage difference between the cSZ and rSZ posterior median values across the sample for $P_0$ and $\beta_\mathrm{P}$ to be 6.7\% and 1.3\%, respectively. Both results are consistent with the findings of \citet{2026A&A...707A..32D}. In addition, the uncertainties on the pressure profiles remain comparable between cSZ and rSZ.\\
\indent
As a consistency check, our cSZ pressure profiles of \clone, \cltwo, and \clthree\ agree with the CHEX-MATE profiles of \citet{opi23}, despite a slight difference in the profile centering between the two analyses (Appendix~\ref{app:xmmcompare}). Given the linear dependence of $y$ on pressure, and the size of the SPT beam, the SZ data constrain the pressure profiles from $\approx$0.2\rfive\ outwards. The \textit{Planck} data add large-scale coverage beyond \rfive, so our pressure profiles remain reliable out to \rtwo. In principle, they can be extended beyond \rtwo, but the outer extent of our analysis is instead limited by our density profiles.
\subsubsection{Temperature}
\label{sec:tempprof}
\begin{figure*}
    \centering
    \includegraphics[width=0.99\linewidth]{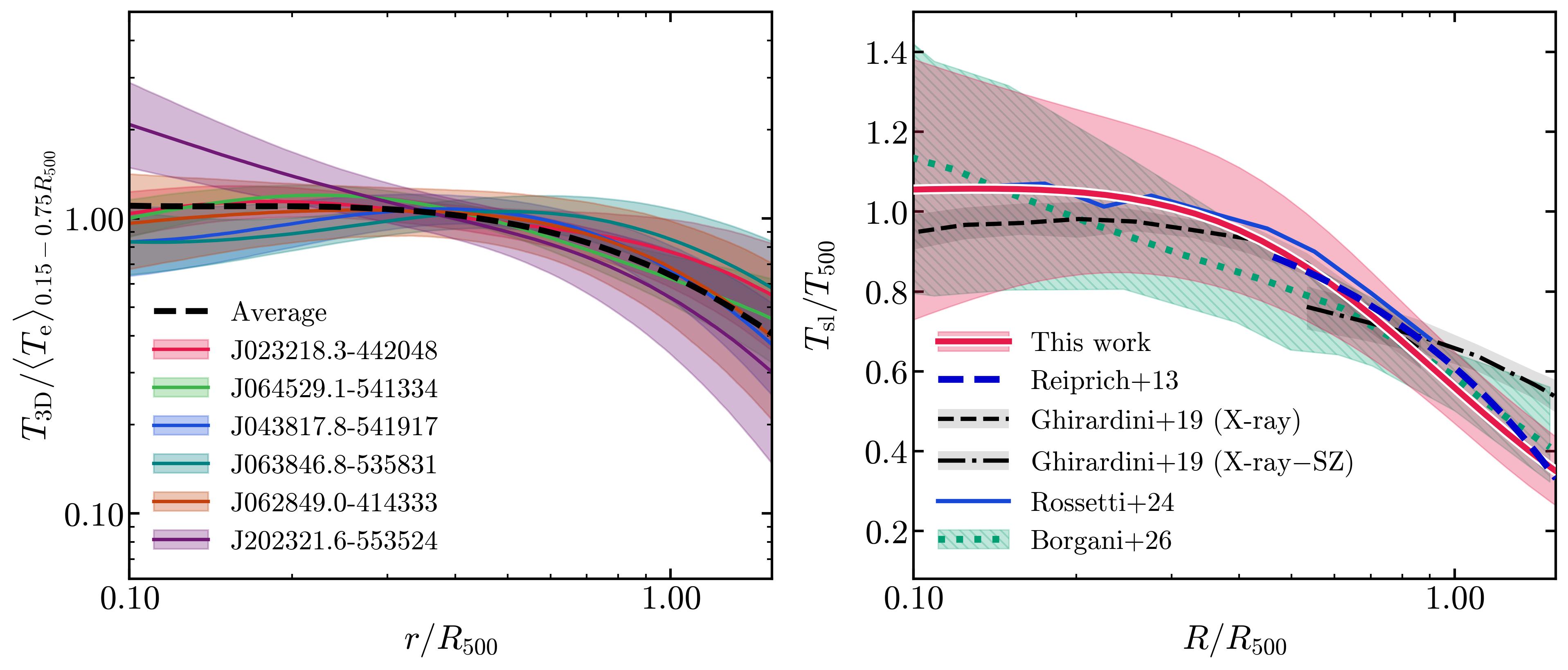}
    \caption{\textit{Left panel}: 3D temperature profiles derived from our density and rSZ pressure profiles, normalized by their average 3D temperatures in the radial range 0.15--0.75\rfive. The black dashed line represents the average 3D profile of the six clusters. \textit{Right panel}: Average projected ($T_\mathrm{sl}$) temperature profile of our sample (red), compared to the average projected profiles of \citet[][dashed dark blue]{2013SSRv..177..195R}, \citetalias{2019A&A...621A..41G} (X-ray: dashed black, X-ray--SZ: dot-dashed black), \citet[][solid blue]{2024A&A...686A..68R}, and \citet[][dotted green]{2026arXiv260817570B}. All profiles are normalized by $T_{500}$. The red shaded region represents the standard deviation around our average $T_\mathrm{sl}$ profile. }
    \label{fig:tempprofs}
\end{figure*}
In \cref{fig:tempprofs} (left panel), we present the 3D ICM temperature profiles derived using our density (Sect.~\ref{sec:densityprof}) and rSZ pressure (Sect.~\ref{sec:pressprof}) profiles assuming the ideal gas law. We normalized each profile by its average temperature in the radial range 0.15--0.75\rfive. Between 0.8 and 1.54\rfive, the 3D temperature profiles have a median S/N of $\approx$3.5 across the sample, where the S/N of each cluster is the average of the posterior median temperature divided by half of the 68\% credible interval. This S/N is strongly correlated with the \textit{Planck} S/N of the clusters (Pearson correlation coefficient $r_\mathrm{corr}\approx0.9$). This is because our pressure profile reconstruction relies predominantly on \textit{Planck} to constrain the large-scale pressure information. \\
\indent
The clusters \clone, \cltwo, \clthree, \clfour, and \clfive\ exhibit an inward decline in temperature. Their temperature profiles peak at 0.19\rfive, 0.22\rfive, 0.37\rfive, 0.44\rfive, and 0.29\rfive, respectively, and the temperature decline at 0.1\rfive\ is 12\%, 18\%, 27\%, 30\%, and 21\% with respect to the peak value. This is consistent with the characteristic central temperature decline observed in CC clusters \citepalias[e.g.,][]{2019A&A...621A..41G}. Lastly, the cluster \clsix\ exhibits a monotonic inward increase in temperature, reaching $\approx$15\,keV at 0.1\rfive. The average 3D temperature profile of the sample (black dashed line in \cref{fig:tempprofs} left panel) is nearly flat out to $\approx$0.5\rfive, with a normalized value of 1.10 at 0.1\rfive\ and 0.96 at 0.5\rfive. It then declines at larger radii to 0.64 at \rfive\ and 0.41 at \rtwo. This corresponds to an average logarithmic slope of $-0.76$ between 0.5 and 1.54\rfive. The scatter across the sample is the smallest at 0.3--0.5\rfive\ and increases gradually toward larger radii. It also rises toward the inner regions at 0.1\rfive, driven by \clsix. Finally, no cluster deviates from the average by more than $1.4\sigma$ at any radius.  \\
\indent
To compare our profiles to other average 2D profiles from the literature, we projected our 3D profiles along the line of sight following the spectroscopic-like weighting from \citet{2004MNRAS.354...10M}:
\begin{equation}
\label{eq:mazzotatsl}
\begin{aligned}
  T_{\mathrm{sl}} &= \frac{\int W\,T_\mathrm{e}\,\mathrm{d}V}{\int W\,\mathrm{d}V}= \frac{\int W\,\frac{P_\mathrm{e}}{n_\mathrm{e}}\, \mathrm{d}V}{\int W\, \mathrm{d}V},\\
  W &= \frac{n_{\mathrm{e}}^{2}}{T_\mathrm{e}^{3/4}}=\frac{n_\mathrm{e}^{11/4}}{P_\mathrm{e}^{3/4}},
\end{aligned}
\end{equation}
where the line of sight integration extends out to 3\rfive\ to avoid edge effects at \rtwo. Following that, we normalized our 2D temperature profiles using the $T_{500}$ definition from \citetalias{2019A&A...621A..41G}:
\begin{equation}
    \label{eq:t500ghirar}
    T_{500}=8.85\,\mathrm{keV}\left( \frac{M_{500}}{10^{15}\,M_\odot}\right)^{2/3} E(z)^{2/3}\left( \frac{\mu}{0.6}\right),
\end{equation}
where $\mu=0.6$ is the mean molecular weight per particle. The average $T_\mathrm{sl}/T_{500}$ profile of our sample is shown as a solid red line in \cref{fig:tempprofs} (right panel), with its standard deviation as the red shaded region. In the same panel, we compare it to the average temperature profiles of \citet[][derived from 162 \textit{Suzaku} temperature measurements]{2013SSRv..177..195R}, the X-COP sample \citepalias{2019A&A...621A..41G}, the CHEX-MATE DR1 sample \citep{2024A&A...686A..68R}, and the \texttt{Dianoga} simulations \citep{2026arXiv260817570B}. The profile of \citet{2013SSRv..177..195R} is described by the functional form:
\begin{equation}
\label{eq:reip}
    T_\mathrm{e}= \overline{T}_\mathrm{e} \left[ 1.19-0.84\frac{R}{R_{200}}\right],
\end{equation}
where $\overline{T}_\mathrm{e}$ is the normalization that is typically set to the mean temperature of the cluster. For the comparison, we set $\overline{T}_\mathrm{e}$ to the ratio of the sample average $T_\mathrm{sl}$ in the 0.15--0.75\rfive\ radial range to the sample average $T_{500}$.\\
\begin{table}[h]
\centering
\caption{Logarithmic slope of our average projected temperature profile compared to the reference profiles in two radial ranges.}
\label{tab:slopestemp}
\begin{tabular}{lcc}
\hline\hline
\multirow{2}{*}{Profile} & \multicolumn{2}{c}{Slope} \\
\cline{2-3}
\noalign{\vskip 2pt}
 & 0.60--1.00\,\rfive & 1.00--1.54\,\rfive \\
\hline
This work & $-0.69$ & $-1.04$ \\
\tcitet{2013SSRv..177..195R} & $-0.56$ & $-1.38$ \\
\tcitetalias{2019A&A...621A..41G} (X-ray) & $-0.58$ & -- \\
\tcitetalias{2019A&A...621A..41G} (X-ray--SZ) & -- & $-0.49$ \\
\tcitet{2024A&A...686A..68R} & $-0.58^{a}$ & -- \\
\tcitet{2026arXiv260817570B} & $-0.52$ & $-0.88^{b}$ \\
\hline
\end{tabular}
\tablefoot{Computed up to the profile's outer extent: $^{(a)}$0.90\rfive; $^{(b)}$1.50\rfive.}
\end{table}
\indent
In \cref{fig:tempprofs} (right panel), our average projected temperature profile agrees well with all the reference profiles in the radial range 0.1--0.9\rfive, with differences of less than 9\%. At larger radii, the average X-COP profile flattens out to \rtwo, whereas the profiles of \citet{2013SSRv..177..195R} and \citet{2026arXiv260817570B}, the other two that extend to \rtwo, remain in agreement with ours between \rfive\ and \rtwo\ to within 1.2\% and 8\%, respectively. We estimated the logarithmic slopes of all the profiles displayed in \cref{fig:tempprofs} (right panel) in the radial ranges 0.6--1\rfive\ and 1--1.54\rfive\ and list them in \cref{tab:slopestemp}. Within \rfive, the slope of \citetalias{2019A&A...621A..41G} differs by 16\% from our slope, while the other three differ by 15.9\% \citep{2024A&A...686A..68R}, 18.8\% \citep{2013SSRv..177..195R} and 24.6\% \citep{2026arXiv260817570B}. Beyond \rfive, the slope of \citet{2026arXiv260817570B} is closer to ours, differing by only 15\%, whereas that of \citet{2013SSRv..177..195R} steepens further and exceeds ours by 32.7\%. The X-COP profile of \citetalias{2019A&A...621A..41G} is shallower than ours, with the difference starting as early as $\approx$0.35\rfive. In terms of the actual values, it lies 37\% above our values at \rtwo. A partial reason for the shallower X-COP profile is that, similar to us, they derive the temperature beyond $\approx$0.7\rfive\ from the ratio of pressure and density, but using only cSZ pressure profiles. The relativistic correction increases with temperature, so cSZ pressure profiles underestimate the pressure more in the hot inner regions than in the cooler outskirts. According to \citet{2026A&A...707A..32D} and our \cref{fig:cSZrSZpressureprofiles}, this underestimation amounts to $\approx$5--8\% on average, and the logarithmic slope of the cSZ pressure profile is shallower by upto $\approx$6\% between \rfive\ and \rtwo. This results in a flatter pressure and, consequently, a flatter temperature profile by $\approx$10\% (\cref{fig:temp_slope_compare}). Despite these differences with the X-COP profile beyond \rfive, our temperature reconstruction method recovers the expected ICM temperature structure consistently with respect to the average spectroscopic temperature profiles and hydrodynamical simulations. In future work, extending this analysis to the parent sample will allow us to place tighter constraints on the temperature structure beyond \rfive.

\subsubsection{Entropy}
\label{sec:entropyprof}
Similar to our temperature profiles (Sect.~\ref{sec:tempprof}), we combined our density (Sect.~\ref{sec:densityprof}) and rSZ pressure (Sect.~\ref{sec:pressprof}) profiles to extract the entropy profiles of the ICM as:
\begin{equation}
\label{eq:entropy}
    K(r)=\frac{P_\mathrm{e} (r)}{n_\mathrm{e}(r) ^{5/3}}.
\end{equation}
To compare our profiles to the expected self-similar entropy profile shape, we used the \citet{pratt10} functional form:
\begin{equation}
    \frac{K(r)}{K_{500}}=1.42\left( \frac{r}{R_{500}}\right)^{1.1}.
\end{equation}
The ICM entropy has a redshift and mass dependence under the assumption of a pure gravitational collapse \citep[e.g.,][]{2005MNRAS.364..909V,2024A&A...691A.340R} such that $K_{500}$ follows the expression:
\begin{equation}
    K_{500}=106\left( \frac{M_{500}}{10^{14}\,M_\odot}\right)^{2/3}E(z)^{-2/3} f_\mathrm{b}^{-2/3}\, \unit{keV.cm^{2}},
\end{equation}
where $f_\mathrm{b}=0.16$ \citep{2016A&A...594A..13P}. In \cref{fig:entropy_mass} (left panel), we show the ICM entropy profiles of all our clusters scaled by their respective $K_{500}$. Within 0.3\rfive, the behavior of our entropy profiles is consistent with that of our temperature profiles (Sect.~\ref{sec:tempprof}). The NCC cluster, \clsix, shows the characteristic flattening of the profile inwards, with an inner logarithmic slope of 0.1, which corresponds to a $90.5\%$ deviation from the self-similar prediction of $1.1$. The remaining clusters continue their inward decline, with slopes in the range $0.82$--$1.30$, and deviating from the self-similar expectation by $7.4$--$25.1\%$. These deviations, together with the mild entropy excess
above the self-similar baseline out to $\sim$0.7\rfive\ arise from several non-gravitational processes such as radiative cooling and AGN feedback, and thermal redistribution processes such as convection and gas mixing. Within 0.1\rfive, these departures from self-similarity increase significantly (e.g., \citetalias{2019A&A...621A..41G}; \citealp{2024A&A...691A.340R}); however, the angular resolution of our data does not allow us to observe those in our profiles.\\
\indent
In the radial range 0.7--1\rfive, the slopes of our profiles follow the self-similar slope of \citet{pratt10} to within $\approx$30\%. Beyond \rfive, our profiles show no significant signs of the debated flattening observed in the outskirts \citep[e.g.,][]{2012MNRAS.427L..45W,2014ApJ...783...76F}, and each of them is consistent with the self-similar profile to within 0.7$\sigma$. This can be seen in the average entropy profile (black solid line) in \cref{fig:entropy_mass} (left panel), which follows the X-COP entropy profile of \citetalias{2019A&A...621A..41G} closely out to $\approx$0.45\rfive\ and then stays above the self-similar profile out to \rtwo. \\
\indent
As with our temperature profiles, the reliability of our entropy profiles out to \rtwo\ follows directly from our density and pressure profiles, although it depends more strongly on density (Eq.~\ref{eq:entropy}). Several systematic biases in the density profiles, such as gas clumping and the extrapolation of a parametric model
into the background-dominated regime, can therefore propagate into the entropy profiles and contribute to profile flattening in the outskirts. However, we do not observe any significant flattening in our
entropy profiles out to \rtwo. Unresolved clumping biases the density high and hence the entropy low, but for the clumping expected near \rtwo\ ($\sqrt{C}\sim1.1$--$1.25$, with $C = \langle n_\mathrm{e}^2\rangle/\langle n_\mathrm{e}\rangle^2$; \citealt{2015MNRAS.447.2198E}) this bias is comparable to our statistical uncertainties. Moreover, the shallow eRASS:1 exposure
($\approx$0.25\,ks on average), together with the wide surface
brightness bins and the large eROSITA PSF, limits our ability to resolve and mask individual clumps. In addition, nonthermal pressure support can lead to flatter entropy slopes in the outskirts \citep{2020MNRAS.495..864A}, but investigating it requires simulations and/or weak-lensing (WL) masses, which is beyond the scope of this work.
\subsection{Gas and total mass profiles}
\label{sec:massprof}
\begin{figure*}
    \centering
    \includegraphics[width=0.49\linewidth]{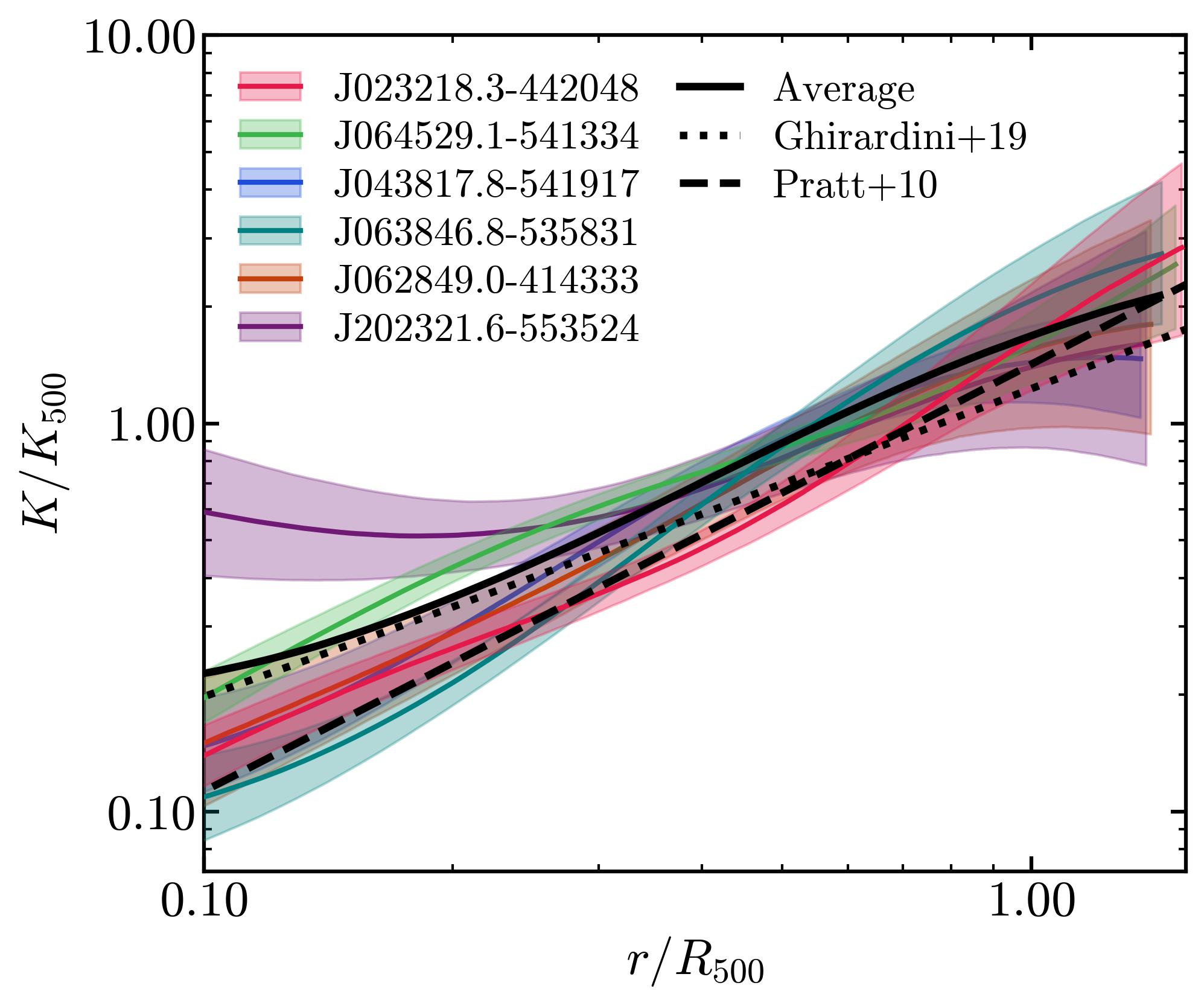}
    \includegraphics[width=0.49\linewidth]{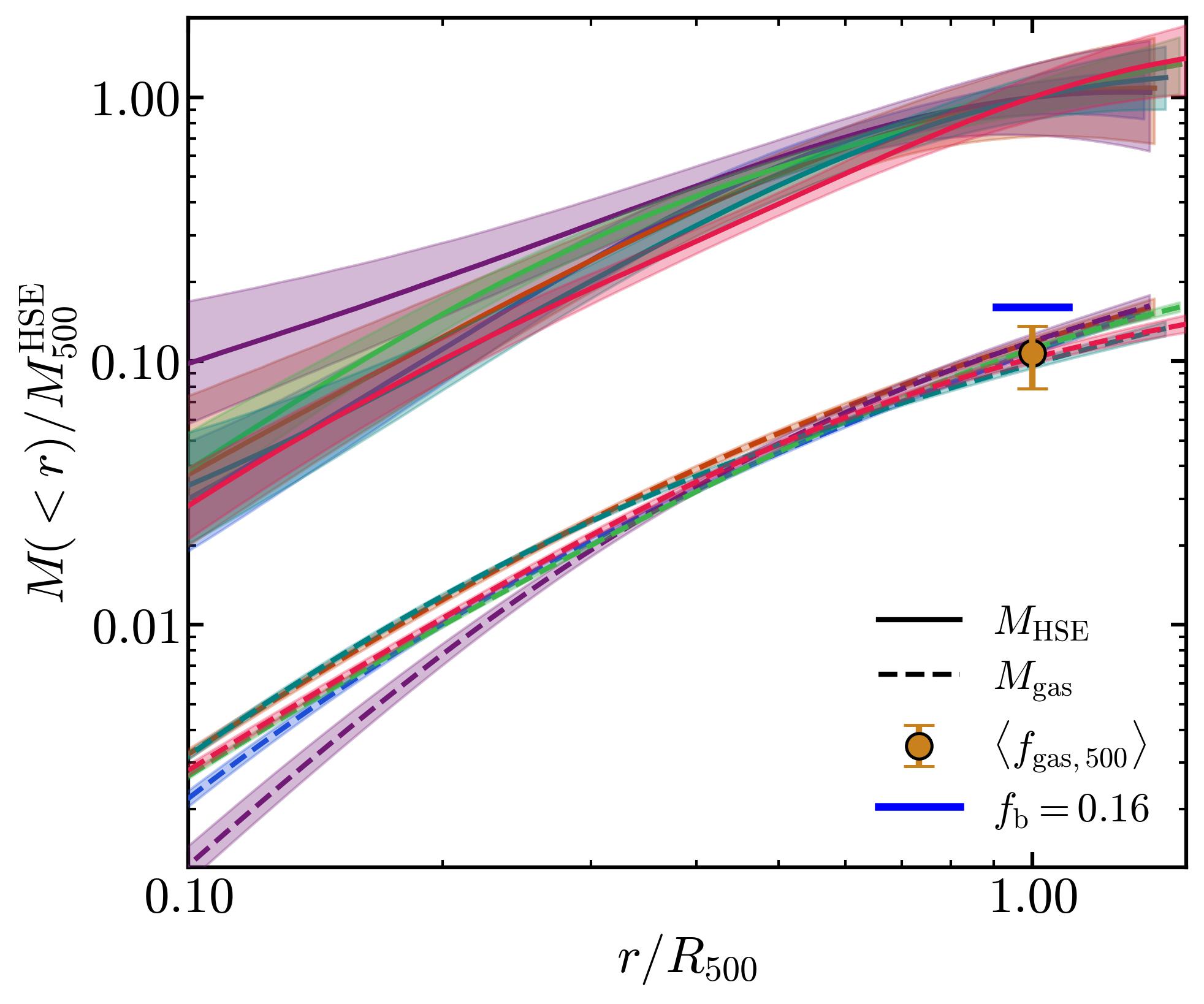}
    \caption{\textit{Left panel}: Entropy profiles of all clusters in our sample, normalized by their respective $K_{500}$. The solid black line shows our average entropy profile. The black dotted line shows the average X-COP entropy profile from \citetalias{2019A&A...621A..41G}, and the dashed line shows the self-similar profile with slope $K(r)\propto r^{1.1}$ from \citet{pratt10}. \textit{Right panel}: Total mass (solid lines) and gas mass (dashed lines) profiles of all clusters in our sample, normalized by their respective $M_{500}$. The orange point shows our sample average $f_\mathrm{gas,500}$, with the error bar giving the standard deviation. The solid blue line shows the cosmic baryon fraction ($f_\mathrm{b}$) from \citet{2016A&A...594A..13P}. In both panels, the colored shaded regions represent our profile uncertainties, and all profiles are plotted out to the $R_{200}$ derived from their respective hydrostatic mass profiles.}
    \label{fig:entropy_mass}
\end{figure*}
We extracted the gas mass profiles of the clusters in our sample by integrating our eROSITA density profiles (Sect.~\ref{sec:densityprof}) as:
\begin{equation}
    M_\mathrm{gas} (<r) =4\pi\mu_\mathrm{e}m_\mathrm{p}\int_0^r n_\mathrm{e}(r')r'^2\,\mathrm{d}r',
\end{equation}
where $\mu_\mathrm{e}=1.16$ is the mean molecular weight per free electron and $m_\mathrm{p}$ is the proton mass. For the total mass profiles, we assumed that the ICM is in hydrostatic equilibrium and combined our density and rSZ pressure (Sect.~\ref{sec:pressprof}) profiles to estimate the joint X-ray--SZ hydrostatic mass profiles. Under hydrostatic equilibrium:
\begin{equation}
\label{eq:hydroequil}
    \frac{\mathrm{d}P_\mathrm{e}(r)}{\mathrm{d}r}=- \mu m_\mathrm{p} n_\mathrm{e}(r)\frac{GM(<r)}{r^2}.
\end{equation}
Using \cref{eq:hydroequil}, we derived the total hydrostatic mass within $r$ using the expression:
\begin{equation}
    M_\mathrm{HSE} (<r) =-\frac{r^2}{G \mu m_\mathrm{p} n_\mathrm{e}(r)} \frac{\mathrm{d}P_\mathrm{e}(r)}{\mathrm{d}r}.
\end{equation}
In \cref{fig:entropy_mass} (right panel), we display our hydrostatic and gas mass profiles, normalized by their respective $M_{500}$. Each profile is plotted out to the \rtwo\ of the corresponding cluster, as derived from its hydrostatic mass profile (the corresponding $M_{200}$, $M_\mathrm{gas,200}$, and $f_\mathrm{gas,200}$ are listed in \cref{tab:masses200}). We note that none of the clusters exhibit the nonphysical hydrostatic mass turnover associated with an underconstrained outer pressure or density slope. In \cref{tab:masses}, we list our $M_{500}$ estimates and compare our mass profile values at the $R_{500}$ reported in the eRASS:1 \citep{2024A&A...685A.106B}, SPT-SZ \citep{2019ApJ...878...55B}, and PSZ2 \citep{2016A&A...594A..27P} catalogs with the corresponding mass estimates from these catalogs derived from mass--observable scaling relations. Within the same apertures, our joint X-ray–SZ hydrostatic masses agree with the eRASS:1 and SPT-SZ catalog values, with median offsets of $-0.11\sigma$ ($-4\%$) and $-0.34\sigma$ ($-9\%$), respectively. The PSZ2 masses, by contrast, are lower than ours by a median $0.87\sigma$ ($\approx$14\%). The significance of the $M_\mathrm{HSE}$--PSZ2 offset is positive for all six clusters ($0.03$--$1.80\sigma$), with percentage differences ranging from $\approx$1\% to $\approx$41\%. On the other hand, the eRASS:1 and SPT-SZ $M_{500}$ comparisons show both positive and negative significances, ranging between $-1.48$ and $0.54\sigma$ and between $-1.70$ and $0.44\sigma$, respectively.\\
\begin{table}
\centering
\caption{Hydrostatic masses within \rfive\ for each cluster in our sample. Uncertainties are the 16th--84th percentile ranges.}
\label{tab:masses}
\setlength{\tabcolsep}{3pt}
\begin{tabular}{lcccc}
\hline\hline
Cluster & $M_\mathrm{500}$ & \multicolumn{3}{c}{$\Delta$ [$\sigma$]} \\
\cline{3-5}
 & [$10^{14}\,M_\odot$] & PSZ2 & SPT-SZ & eRASS:1 \\
\hline
J023218.3$-$442048 & $13.06\substack{+2.59\\-2.40}$ & $+1.80$ & $+0.44$ & $+0.48$ \\[4pt]
J064529.1$-$541334 & $9.69\substack{+1.36\\-1.24}$  & $+1.08$ & $-0.15$ & $+0.54$ \\[4pt]
J043817.8$-$541917 & $8.36\substack{+1.14\\-1.18}$  & $+0.67$ & $-1.02$ & $-0.76$ \\[4pt]
J063846.8$-$535831 & $10.38\substack{+2.11\\-1.85}$ & $+1.57$ & $-0.30$ & $+0.21$ \\[4pt]
J062849.0$-$414333 & $4.43\substack{+1.47\\-1.29}$  & $+0.36$ & $-1.70$ & $-1.48$ \\[4pt]
J202321.6$-$553524 & $6.75\substack{+2.26\\-1.90}$  & $+0.03$ & $-0.38$ & $-0.42$ \\[4pt]
\hline
Median $\Delta$ [$\sigma$] & -- & $0.87$ & $-0.34$ & $-0.11$ \\
Median $\Delta M/M_\mathrm{cat}$ [\%] & -- & $+14$ & $-9$ & $-4$ \\
\hline
\end{tabular}
\tablefoot{$\Delta$ is the difference between our hydrostatic mass profile evaluated at the catalog \rfive\ and the catalog mass, in units of the combined uncertainty: $\Delta=(M_\mathrm{HSE}-M_\mathrm{cat})/(\sigma_\mathrm{HSE}^2+\sigma_\mathrm{cat}^2)^{1/2}$, where $\sigma_\mathrm{HSE}$ is half of the 16th--84th percentile range. $\Delta M/M_\mathrm{cat}=(M_\mathrm{HSE}-M_\mathrm{cat})/M_\mathrm{cat}$ is the corresponding fractional difference. Positive values indicate a hydrostatic mass larger than the catalog mass. The last two rows give the medians of the signed values.}
\end{table}
\indent
We note that the offset between PSZ2 and SPT-SZ masses is a known effect. \citet{2016A&A...594A..27P} reported that SPT-SZ masses are on average 20\% larger than the PSZ2 masses, and identified \clfive\ as the only matched cluster for which the two mass estimates differ by more than $3\sigma$ ($3.5\sigma$). Notably, for \clfive\ our mass agrees with PSZ2 ($0.36\sigma$) but is lower than the SPT-SZ and eRASS:1 values, again consistent with the PSZ2--SPT-SZ discrepancy. This discrepancy comes from the differences in mass calibration. The PSZ2 masses are hydrostatic-equivalent masses derived from the \textit{Planck} $Y_{500}$--$M_{500}$ relation, which is calibrated on \textit{XMM-Newton} $Y_\mathrm{X}$ masses without any correction for hydrostatic bias, and from $Y_{500}$ measured assuming a cSZ spectrum \citep{2016A&A...594A..27P}. The SPT-SZ and eRASS:1 masses are instead derived from WL calibrated mass-observable relations and should therefore be unbiased on average. Although our masses are also hydrostatic, they lie closer to the eRASS:1 and SPT-SZ values because of the rSZ correction to the pressure profiles. Without it, our masses are lower than eRASS:1 and SPT-SZ by $\approx$18\% and consistent with PSZ2 within $\approx$5\% ($\approx$1$\sigma$). This is a conservative comparison, since the PSZ2 uncertainties include statistical errors only and are therefore lower limits. Our results suggest that part of the offset between hydrostatic and WL calibrated masses, usually attributed to hydrostatic mass bias \citep[e.g.,][]{2019SSRv..215...25P}, comes from neglecting relativistic corrections. This is consistent with \citet{2019MNRAS.483.3459R}, who showed that omitting rSZ in the \textit{Planck} cSZ power-spectrum analysis leads to an overestimate of the hydrostatic mass bias, and that correcting for it brings the mass bias closer to the values predicted by hydrodynamical simulations. In the future, our parent sample (Sect.~\ref{sec:sample}), which spans a wider temperature range, will allow us to quantify the impact of the rSZ correction on the hydrostatic mass bias as a function of temperature.\\
\indent
Comparing our gas mass profiles to the values reported in the eRASS:1 catalog, we observe a median absolute difference of $\approx$5\% ($\approx$0.72$\sigma$) at \rfive. Our $M_\mathrm{gas,500}$ values show both positive and negative offsets from the eRASS:1 values, with the largest offsets shown by \clthree\ (10\%, 1.72$\sigma$) and \clfour\ (7\%, 1.57$\sigma$). In \cref{fig:entropy_mass} (right panel), our gas mass profiles are normalized by their respective $M_{500}$, such that the profile values at \rfive\ give $f_\mathrm{gas,500}$. Our sample mean and standard deviation, $\langle f_\mathrm{gas,500}\rangle=0.11\pm0.03$ (orange point), matches the eRASS:1 mean of 0.11 for the same clusters. As expected, our $\langle f_\mathrm{gas,500}\rangle$ lies below the cosmic baryon fraction, since a fraction of the baryons are locked in stars ($f_\star\approx0.015$) and the gas is mildly depleted within \rfive\ ($Y_\mathrm{b}\approx0.94$), giving an expected $f_\mathrm{gas,500}\approx0.13$ \citep{2019A&A...621A..40E}. Our value is slightly lower but consistent with this expectation within the sample scatter.

\section{Conclusions}
\label{sec:conclusion}
In this pilot analysis, we combined X-ray data from eROSITA with millimetric data from \textit{Planck} and SPT to derive gas density and pressure profiles, respectively, out to \rtwo\ for a sample of six clusters in the redshift range $z\in [0.16,0.42]$. These profiles served as the building blocks for our subsequent reconstruction of thermodynamic profiles, such as gas temperature and entropy, without the use of spectroscopic temperature profiles. Our main results can be summarized as follows:
\begin{enumerate}
    \item[--] Our eROSITA density profiles are consistent with the average density profiles of \citet{2012A&A...541A..57E}, \citetalias{2019A&A...621A..41G}, and \citet{2023MNRAS.525..898L}, and our joint \textit{Planck}--SPT rSZ pressure profiles are consistent with those of \citet{2010A&A...517A..92A} and \citet{2013A&A...550A.131P}, although steeper by 7\% and 13--16\%, respectively (Sects.~\ref{sec:densityprof} and \ref{sec:pressprof}).
    \item[--] For the three CHEX-MATE clusters in our sample, our cSZ pressure profiles reproduce those of \citet{opi23}, and our density profiles agree with the \textit{XMM-Newton} density profiles obtained independently with the method of \citet{2026A&A...707A..32D}, extending them out to \rtwo\ (Appendix~\ref{app:xmmcompare}). 
    \item[--] We extended the joint \textit{Planck}--SPT pressure profile reconstruction to include relativistic corrections. The resulting rSZ profiles have a higher normalization than the cSZ ones for all clusters, differing by 2--20\% across the entire radial range, and in agreement with \citet{2026A&A...707A..32D}. On average, the correction steepens the profiles beyond $\approx$0.8\rfive\ (Sect.~\ref{sec:pressprof}).
    \item[--] Our spectroscopy-free 3D temperature profiles, derived from eROSITA density and rSZ pressure, reach out to \rtwo. Once projected with the spectroscopic-like weighting, our sample average agrees with the average projected profiles of \textit{Suzaku}, X-COP, CHEX-MATE, and the \texttt{Dianoga} simulations to within 9\% in the range 0.1--0.9\rfive. Between \rfive\ and \rtwo, it remains consistent with \citet{2013SSRv..177..195R} and \citet{2026arXiv260817570B} to within 1.2\% and 8\%, respectively, whereas the X-COP profile of \citetalias{2019A&A...621A..41G} is significantly flatter. We attribute this difference in part to X-COP's use of cSZ pressure, which neglects the relativistic correction and yields shallower outer pressure, and hence temperature, profiles (Sect.~\ref{sec:tempprof}).
    \item[--] Our entropy profiles follow the self-similar relation \mbox{$K(r)\propto r^{1.1}$} of \citet{2005MNRAS.364..909V} and \citet{pratt10} from 0.7\rfive\ out to \rtwo, and show no significant signs of flattening beyond \rfive\ (Sect.~\ref{sec:entropyprof}).
    \item[--] Our hydrostatic masses are only slightly lower than the WL calibrated eRASS:1 and SPT-SZ values (by 4\% and 9\% in median), while PSZ2 masses are $\approx$14\% lower than ours. Without the rSZ correction, our masses are $\approx$18\% lower than eRASS:1 and SPT-SZ and closer to PSZ2, suggesting that neglecting rSZ correction contributes to the apparent hydrostatic bias (Sect.~\ref{sec:massprof}). 
    \item[--] Our gas masses agree with the eRASS:1 catalog values at \rfive\ to within 10\% ($1.72\sigma$) for all clusters, with a median difference of $\approx$5\%, and our mean gas fraction, $\langle f_\mathrm{gas,500}\rangle=0.11\pm0.03$, matches that of eRASS:1 for the same clusters (Sect.~\ref{sec:massprof}).
\end{enumerate}
Overall, our method provides an independent approach to probing the thermodynamics of the ICM in cluster outskirts, where background domination and low surface brightness hinder robust X-ray spectroscopic temperature measurements and have so far limited the exploration of gas thermodynamics beyond \rfive. Until future low-background X-ray observatories become available, this spectroscopy-free approach offers a practical route to extracting ICM thermodynamics deep into the outskirts. With this work, we demonstrate that the combination of eROSITA, \textit{Planck}, and SPT data yields reliable thermodynamic profiles out to \rtwo\ across the redshift range of our sample. In the future, we will extend this analysis to the full parent sample (Sect.~\ref{sec:sample}) and carry out a statistical study of the thermodynamic profiles in the outskirts. In particular, we will quantify the impact of the rSZ correction on the hydrostatic mass bias, the effect of gas clumping on the entropy profiles, and the dependence of the ICM properties beyond \rfive\ on cluster morphology.

\begin{acknowledgements}
This work is based on data from eROSITA, the soft X-ray instrument aboard SRG, a joint Russian-German science mission supported by the Russian Space Agency (Roskosmos), in the interests of the Russian Academy of Sciences represented by its Space Research Institute (IKI), and the Deutsches Zentrum für Luft- und Raumfahrt (DLR). The SRG spacecraft was built by Lavochkin Association (NPOL) and its subcontractors, and is operated by NPOL with support from the Max Planck Institute for Extraterrestrial Physics (MPE). The development and construction of the eROSITA X-ray instrument was led by MPE, with contributions from the Dr. Karl Remeis Observatory Bamberg \& ECAP (FAU Erlangen-Nuernberg), the University of Hamburg Observatory, the Leibniz Institute for Astrophysics Potsdam (AIP), and the Institute for Astronomy and Astrophysics of the University of Tübingen, with the support of DLR and the Max Planck Society. The Argelander Institute for Astronomy of the University of Bonn and the Ludwig Maximilians Universität Munich also participated in the science preparation for eROSITA. The eROSITA data shown here were processed using the eSASS software system developed by the German eROSITA consortium. AS, HB, FDL, and PM acknowledge the support by INFN through the InDark initiative.
HB, FDL, and PM also acknowledge the financial contribution from the contract Prin-MUR 2022 supported by Next Generation EU (M4.C2.1.1, n.20227RNLY3 \textit{The concordance cosmological model: stress-tests with galaxy clusters}). AV acknowledges support from the German Federal Ministry of Research, Technology and Space (BMFTR) provided through the German Space Agency (DLR) under project 50OR2518.
TR and AV acknowledge funding from the Deutsche Forschungsgemeinschaft (DFG, German Research Foundation) under Germany’s Excellence Strategy – EXC 3037 – 533607693. AL acknowledges support from the National Natural Science Foundation of China (NSFC-12588202) and National Astronomical Observatories Chinese Academy of Sciences No. E4TQ210. In this work, Claude Code was used to improve the plotting scripts and produce clearer plots. 
\end{acknowledgements}


\bibliographystyle{bibtex/aa} 
\bibliography{references}

\begin{appendix}
\nolinenumbers
\onecolumn
\section{Image gallery}
\begin{figure}[h]
    \centering
    \includegraphics[width=0.85\linewidth]{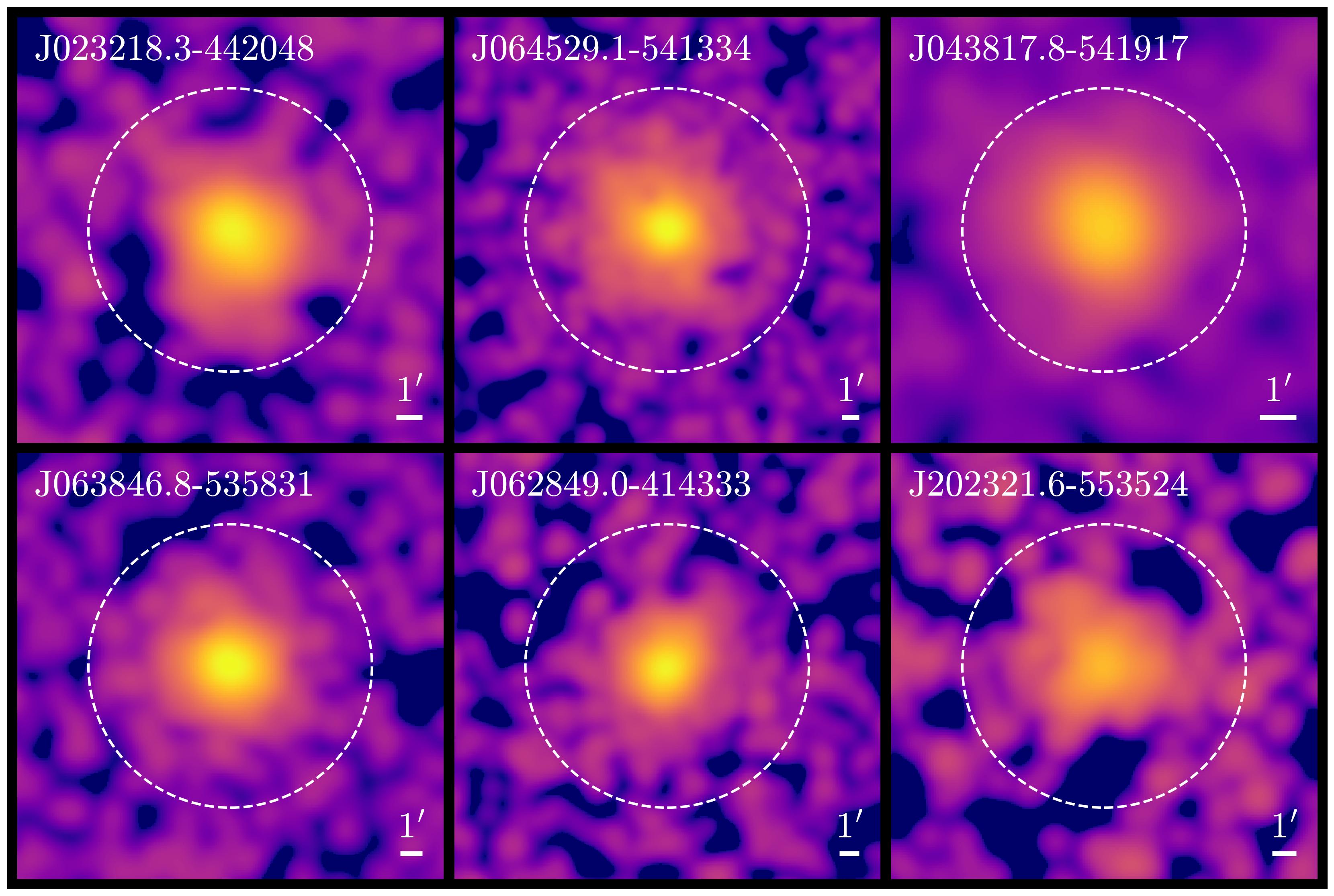}
    \caption{Fully corrected eROSITA images of our sample clusters in the 0.2--2.3\,keV band, smoothed using a Gaussian kernel of $\sigma=8$ pixels. The white dashed circle marks the \rfive\ of each cluster.}
    \label{fig:xrayimg}
\end{figure}

\begin{figure}
    \centering
    \includegraphics[width=0.9\linewidth]{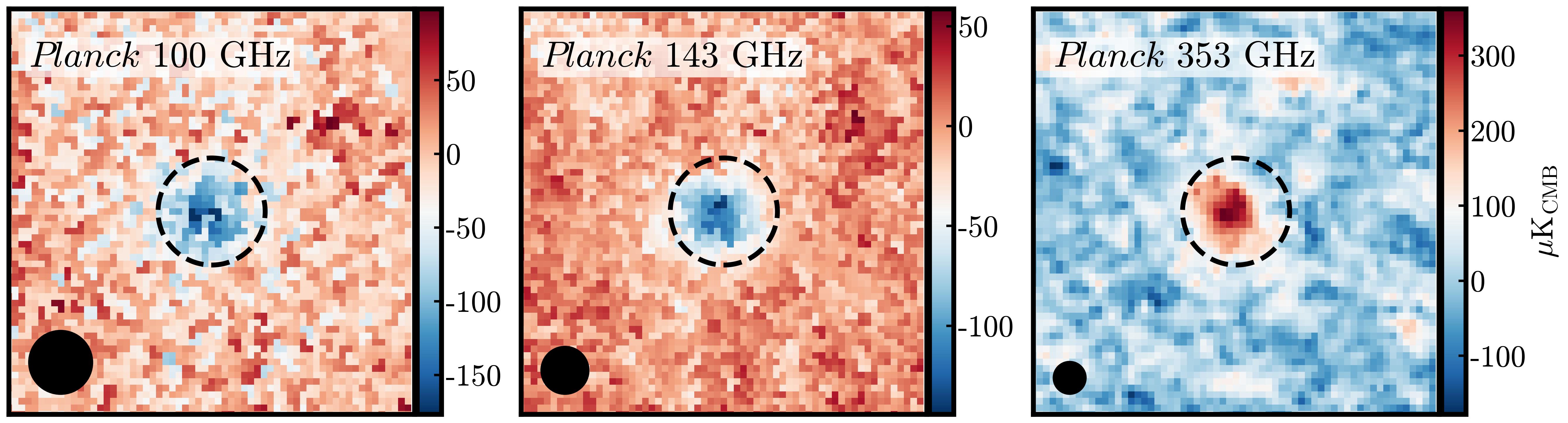}
    \includegraphics[width=0.6\linewidth]{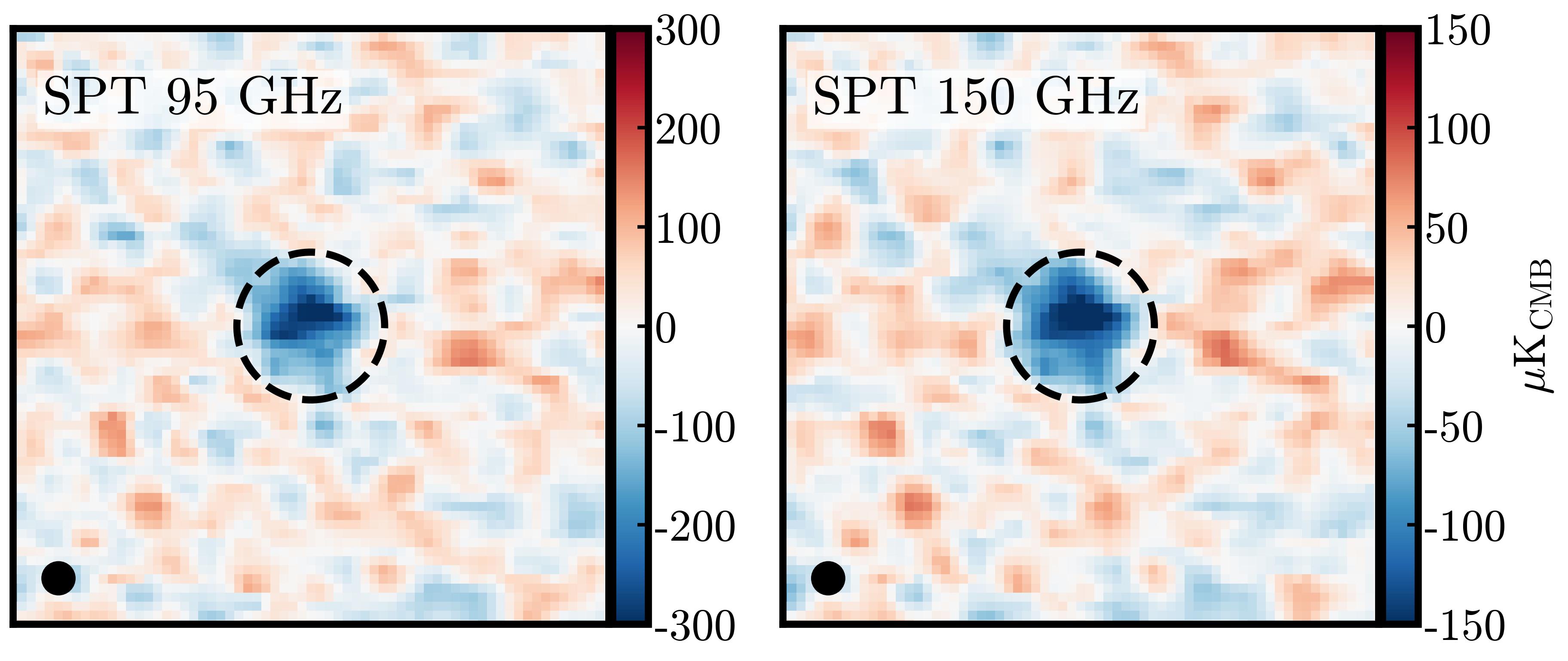}
    \caption{\textit{Planck} and SPT SZ maps of \cltwo, obtained following the data reduction described in Sects.~\ref{sec:planckdr} and \ref{sec:sptdr}. The dashed circle marks the \rfive, and the solid circle indicates the beam FWHM.}
    \label{fig:szmaps}
\end{figure}

\FloatBarrier 

\section{Example fits}
\begin{figure}[!htbp]
    \centering
    \includegraphics[width=0.8\linewidth]{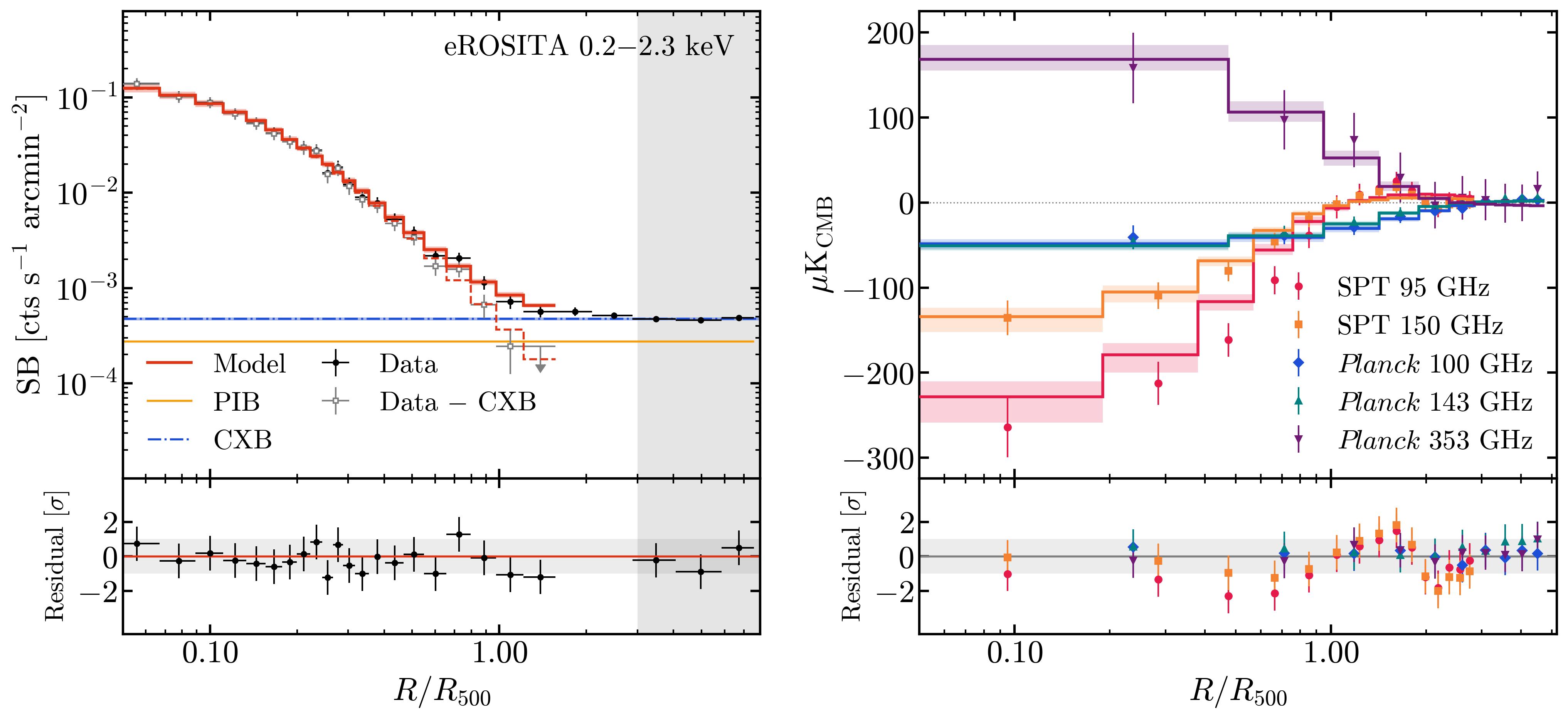}
    \caption{Best-fit density and pressure models of \clthree.
    \textit{Left panel:} eROSITA 0.2--2.3~keV surface brightness profile (black points) and the CXB-subtracted data (grey squares; triangles mark upper limits). Red solid and dashed lines show the total and cluster-only models, and blue dash-dotted and orange lines show the CXB and PIB levels. The grey shaded region marks the range of the CXB systematic test.
\textit{Right panel:} SPT (95, 150~GHz) and \textit{Planck} (100, 143, 353~GHz) SZ profiles with the beam-convolved, bin-averaged pressure model. Lower panels show the residuals, and the grey band marks the $1\sigma$ region.}
    \label{fig:fit_examples}
\end{figure}
\FloatBarrier

\section{Pressure profile comparison}
\begin{figure}[!htbp]
    \centering
    \includegraphics[width=0.95\linewidth]{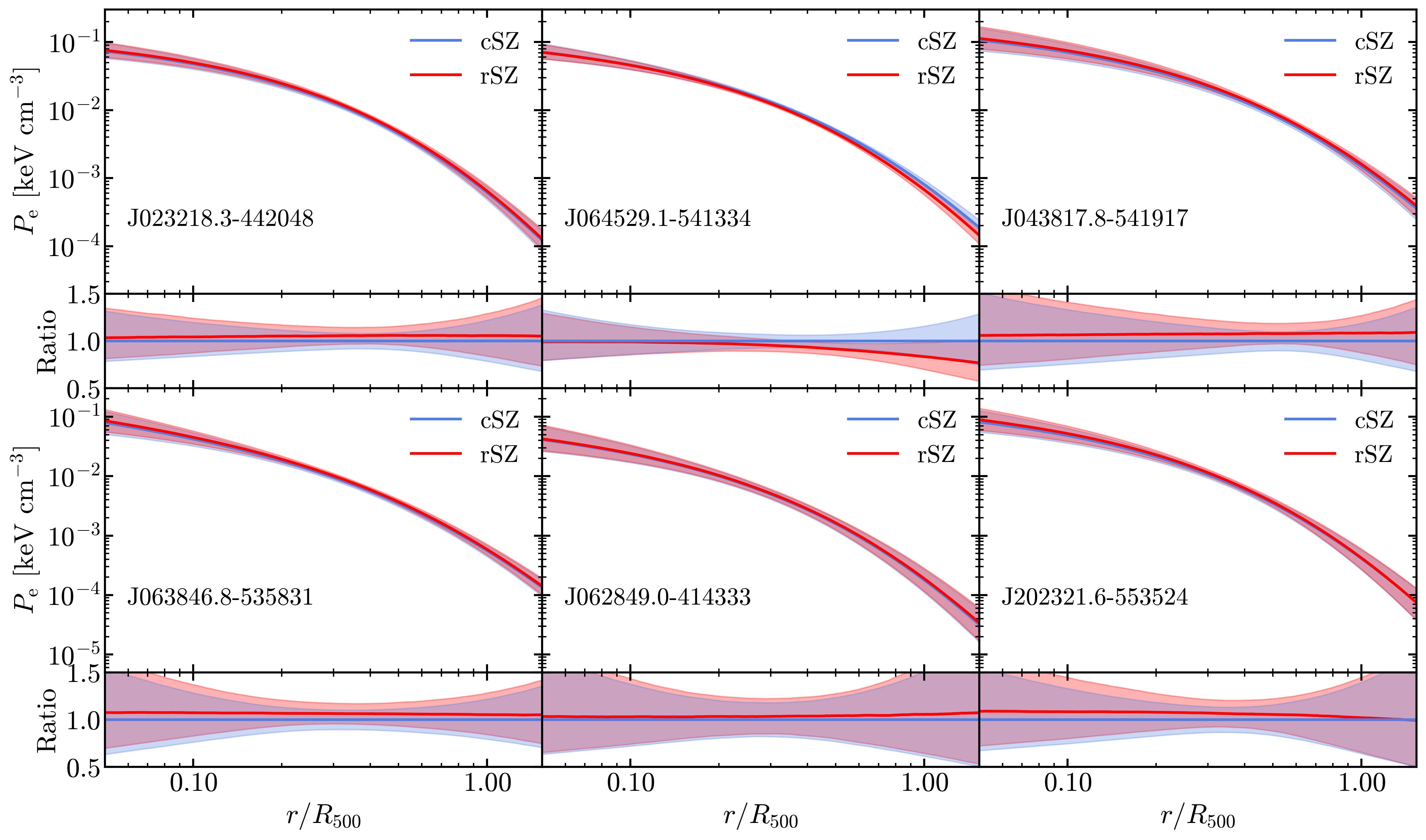}
    \caption{Comparison of the electron pressure profiles reconstructed from the cSZ (blue) and rSZ (red) analyses for the six galaxy clusters in our sample. The shaded regions denote the uncertainties of the profiles. The lower panel of each subplot shows the ratio of the rSZ and cSZ pressure profiles.}
    \label{fig:cSZrSZpressureprofiles}
\end{figure}
\FloatBarrier
\twocolumn
\section{Best-fit models}
\switchonecolumn
\begin{table*}[ht]
\centering
\caption{Posterior median values of the parameters of \cref{eq:ghirarmod} for the six clusters. The quoted uncertainties denote the 16th and 84th percentiles of the posterior distributions.}
\label{tab:density_fitparams}
\begin{tabular}{lccccccc}
\hline \hline
Cluster &
$\mathrm{log}_{10}\,n_0$ &
$\mathrm{log}_{10}\,r_{\rm c}$ &
$\alpha$ &
$\beta_\mathrm{n}$ &
$\mathrm{log}_{10}\,r_{\rm s}$ &
$\epsilon$ &
$\mathrm{log}_{10}\,\mathrm{CXB}$ \\
&
[$\mathrm{cm^{-3}}$] &
[$R_{500}$] &
&
&
[$R_{500}$] & 
&
[\si{counts.s^{-1}.arcmin^{-2}}]
\\
\hline
J023218.3-442048 & $-1.23\substack{+0.28\\-0.20}$ & $-1.87\substack{+0.24\\-0.31}$ & $-$ & $0.38\substack{+0.03\\-0.04}$ & $-0.31\substack{+0.09\\-0.07}$ & $4.05\substack{+0.80\\-0.50}$ & $-3.25\pm{0.01}$\\
J064529.1-541334  & $-1.70\substack{+0.07\\-0.11}$ & $-1.38\substack{+0.14\\-0.09}$ & $-$ & $0.47\pm{0.03}$ & $-0.09\substack{+0.09\\-0.07}$ & $3.86\substack{+0.97\\-0.61}$ & $-3.27\pm{0.01}$ \\
J043817.8-541917  & $-1.82\substack{+0.05\\-0.06}$ & $-0.94\pm{0.06}$ & $-$ & $0.67\substack{+0.03\\-0.04}$ & $-$ & $-$ & $-3.32\pm{0.01}$ \\
J063846.8-535831 & $-2.09\substack{+0.20\\-0.13}$ & $-0.79\substack{+0.09\\-0.13}$ & $0.78\pm{0.44}$ & $0.83\substack{+0.04\\-0.08}$ & $-$ & $-$ & $-3.31\pm{0.01}$ \\
J062849.0-414333 & $-2.58\substack{+0.21\\-0.31}$ & $-0.61\substack{+0.21\\-0.14}$ & $1.71\substack{+0.41\\-0.20}$ & $0.88\substack{+0.11\\-0.18}$ & $-$ & $-$ & $-3.30\pm{0.01}$ \\
J202321.6-553524  & $-2.39\substack{+0.07\\-0.10}$ & $-0.58\substack{+0.14\\-0.09}$ & -- & $0.92\pm{0.17}$ & $-$ & $-$ & $-3.13\pm{0.01}$ \\
\hline
\end{tabular}
\end{table*}
\switchtwocolumn
\begin{table}[h]
\centering
\setlength{\tabcolsep}{2pt}
\caption{Posterior medians of the parameters of \cref{eq:nagai} for the six clusters, with 16th--84th percentile uncertainties. The parameter percentage difference is $\Delta\,[\%] = 100\times(\mathrm{rSZ}-\mathrm{cSZ})/\mathrm{cSZ}$.}
\label{tab:pressure_fitparams}
\begin{tabular}{llccc}
\hline\hline
Cluster &  & $P_0$ & $\beta_\mathrm{P}$ & $\gamma$ \\
\hline

\multirow{3}{*}{J023218.3-442048}
& cSZ & $9.33\pm{3.63}$ & $6.12\pm{0.66}$ & <$0.28$ \\
& rSZ & $9.87\pm{3.61}$ & $6.12\pm{0.60}$ & <$0.27$ \\
& $\Delta$ [\%] & $5.79$ & $0.00$ & -- \\
\hline

\multirow{3}{*}{J064529.1-541334}
& cSZ & $11.10\substack{+4.70\\-6.00}$ & $5.42\substack{+0.74\\-0.53}$ & <$0.41$ \\
& rSZ & $12.00\pm5.20$ & $5.76\substack{+0.72\\-0.52}$ & <$0.38$ \\
& $\Delta$ [\%] & $8.11$ & $6.27$ & -- \\
\hline

\multirow{3}{*}{J043817.8-541917}
& cSZ & $11.50\substack{+4.10\\-7.10}$ & $5.49\pm{0.81}$ & <$0.39$ \\
& rSZ & $12.50\substack{+4.60\\-7.50}$ & $5.50\pm{0.77}$ & <$0.38$ \\
& $\Delta$ [\%] & $8.70$ & $0.18$ & -- \\
\hline

\multirow{3}{*}{J063846.8-535831}
& cSZ & $3.65\substack{+0.90\\-3.04}$ & $4.92\pm{0.75}$ & $0.72\substack{+0.36\\-0.47}$ \\
& rSZ & $3.84\substack{+0.99\\-3.19}$ & $4.92\substack{+0.80\\-0.72}$ & $0.73\substack{+0.34\\-0.46}$ \\
& $\Delta$ [\%] & $5.21$ & $0.00$ & -- \\
\hline

\multirow{3}{*}{J062849.0-414333}
& cSZ & $4.66\substack{+1.51\\-3.53}$ & $6.34\pm{0.87}$ & <$0.61$ \\
& rSZ & $4.82\substack{+1.55\\-3.65}$ & $6.33\pm{0.87}$ & <$0.60$ \\
& $\Delta$ [\%] & $3.43$ & $-0.16$ & -- \\
\hline

\multirow{3}{*}{J202321.6-553524}
& cSZ & $9.92\substack{+3.25\\-7.88}$ & $6.26\pm{1.10}$ & <$0.53$ \\
& rSZ & $10.80\substack{+3.50\\-8.30}$ & $6.36\pm{1.06}$ & <$0.53$ \\
& $\Delta$ [\%] & $8.87$ & $1.60$ & -- \\
\hline

\end{tabular}
\end{table}
\section{$N_\text{H,tot}$ correction simulations}
\begin{table}[H]
\centering
\caption{Parameter values for \cref{eq:sim_model}.}
\label{tab:sim_params}
\begin{tabular}{cc}
\hline\hline
Parameters & Value \\
\hline
\texttt{apec}$_\mathrm{\texttt{LHB}}$ $k_\mathrm{B}T_\mathrm{e}$ [keV] & 0.099 \\
\texttt{apec}$_\mathrm{\texttt{LHB}}$ Norm [cm$^{-5}$ deg$^{-2}$] & 0.0019 \\
\texttt{apec}$_\mathrm{\texttt{MWH}}$ $k_\mathrm{B}T_\mathrm{e}$ [keV] & 0.225 \\
\texttt{apec}$_\mathrm{\texttt{MWH}}$ Norm [cm$^{-5}$ deg$^{-2}$] & 0.0041 \\
\texttt{powerlaw} $\Gamma$ & 1.4 \\
\texttt{powerlaw} Norm [photons\,keV$^{-1}$ cm$^{-2}$ s$^{-1}$ deg$^{-2}$] & 0.0036 \\
\hline
\end{tabular}
\end{table}

\section{Maximum likelihood optimization}
\label{app:mloptimize}
Within our forward modeling framework for density profile reconstruction (Sect.~\ref{sec:densityrecons}), we performed an iterative maximum likelihood optimization and model selection procedure to select the optimum model and its starting parameters for initializing the MCMC sampler. The models and their details are given in \cref{tab:models}.
\begin{table}[H]
    \centering
    \caption{Density models considered in the maximum likelihood optimization and model selection procedure. A checkmark indicates that the parameter is free, and a dash indicates a fixed or excluded term from \cref{eq:ghirarmod}.}
    \label{tab:models}
    \begin{tabular}{ccccc}
    \hline\hline
    Model & Description & $\alpha$ & $r_\mathrm{s}$ & $\epsilon$ \\
    \hline
    1 & Simple $\beta$-model & -- & -- & -- \\
    2 & $\beta$-model with free inner slope & \checkmark & -- & -- \\
    3 & $\beta$-model with outer steepening & -- & \checkmark & \checkmark \\
    4 & Full model (Eq.~\ref{eq:ghirarmod}) & \checkmark & \checkmark & \checkmark \\
    \hline
    \end{tabular}
\end{table}
We start with a simple $\beta$-model, with $\alpha$, $r_\mathrm{s}$, and $\epsilon$ excluded from \cref{eq:ghirarmod}, and progressively increase the model complexity by freeing these parameters one at a time until the full model is recovered. Each model is forward modeled following the procedure described in Sect.~\ref{sec:densityrecons} and iteratively fitted to the surface brightness profile using the \texttt{least\_squares} function from \texttt{scipy} \citep{2020NaMet..17..261V}. At each iteration, the starting point for every free parameter is drawn randomly from its prior range. After the fit, the best performing model is identified using $\chi_\mathrm{red}^2$ and the lowest Bayesian information criterion \citep[BIC,][]{1978AnSta...6..461S}, calculated as:
\begin{equation}
    \mathrm{BIC} = k\ln(n) - 2\ln\mathcal{L}_\mathrm{X}(\boldsymbol{\theta}_\mathrm{X}),
\end{equation}
where $k$ is the number of free parameters in the model and $n$ is the number of data points (radial bins) in the fitted surface brightness profile. The best performing model configuration and its parameters are then forwarded to the MCMC sampler.
\section{Comparison with CHEX-MATE}
\label{app:xmmcompare}
\begin{figure*}
    \centering
    \includegraphics[width=0.98\linewidth]{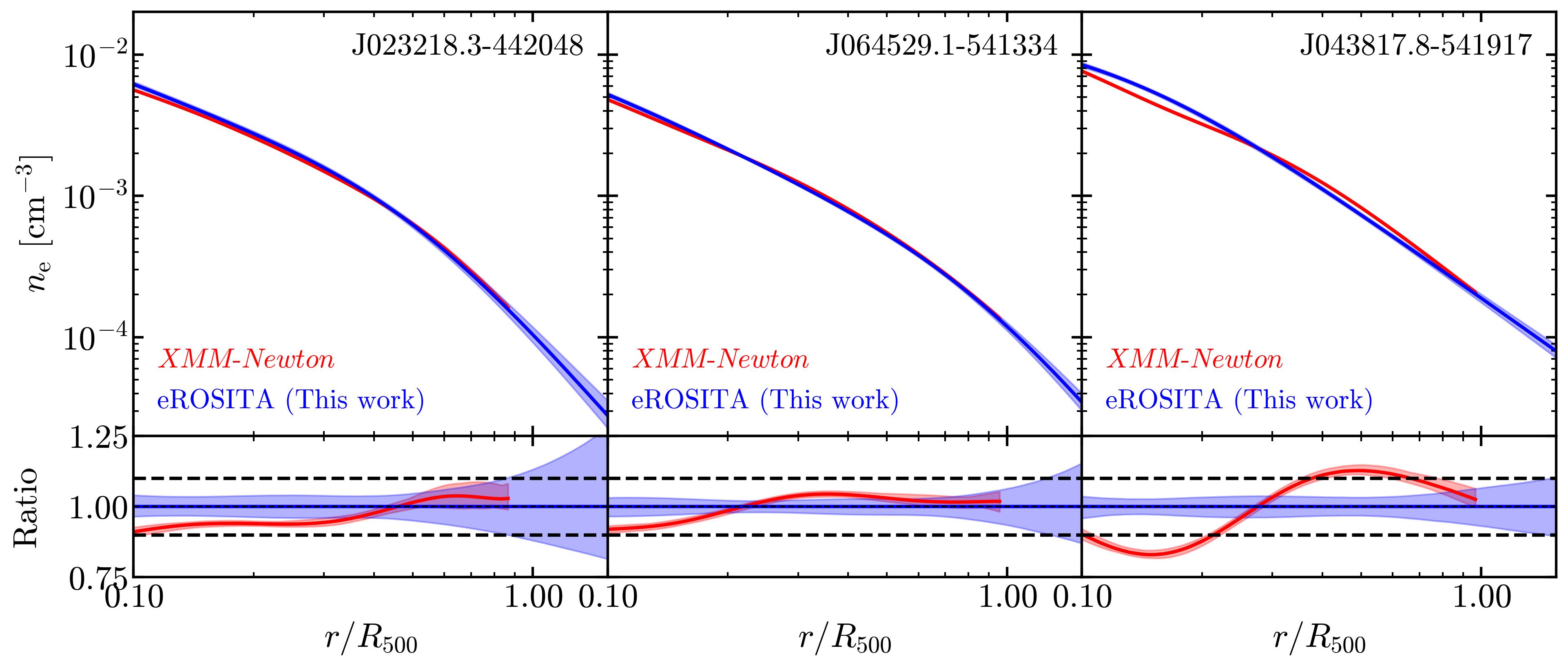}
    \caption{Comparison between the \textit{XMM-Newton} (red) and eROSITA (blue) density profiles of \clone, \cltwo, and \clthree. The shaded regions are the uncertainties of the profiles. The bottom panels show the ratio of the \textit{XMM-Newton} to the eROSITA profiles. The dashed lines mark the $\pm$10\% difference region.}
    \label{fig:xmmcomparison}
\end{figure*}
\begin{figure}[!htbp]
    \centering
    \includegraphics[width=0.95\linewidth]{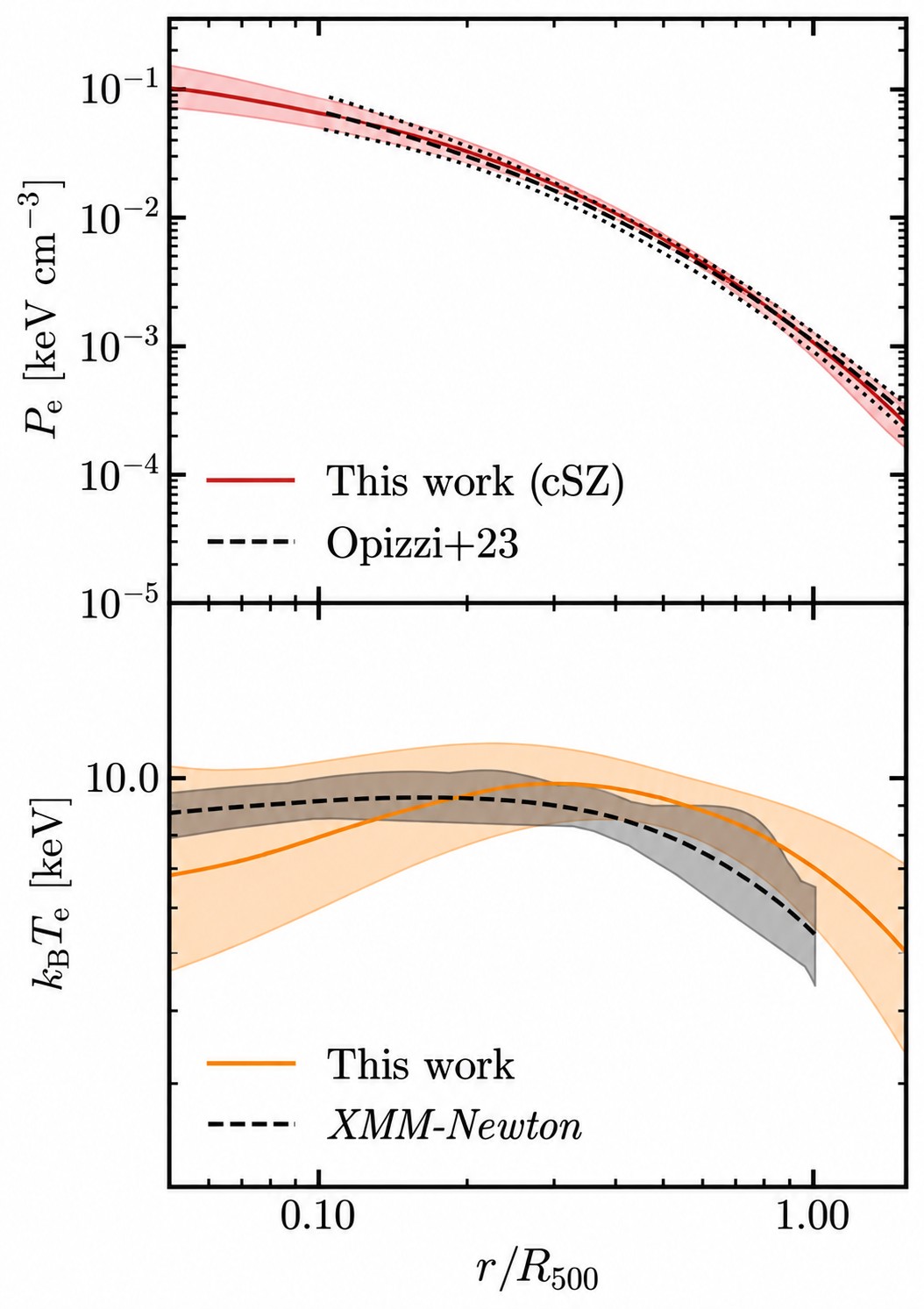}
    \caption{Comparison of our cSZ pressure and 3D temperature profiles for \clthree\ with the CHEX-MATE pressure profile from \citet{opi23} and independently obtained \textit{XMM-Newton} 3D temperature profile. The shaded regions (dotted lines for pressure) represent the profile uncertainties.}
    \label{fig:chexmate_comp}
\end{figure}

To verify the validity of both our X-ray and SZ pipelines, we compared our cSZ pressure (Sect.~\ref{sec:pressprof}), density (Sect.~\ref{sec:densityprof}), and 3D temperature (Sect.~\ref{sec:tempprof}) profiles of the highest-redshift cluster in our sample, \clthree, with the cSZ pressure profile of \citet{opi23} and with the \textit{XMM-Newton} density and 3D temperature profiles obtained independently using the method of \citet{2026A&A...707A..32D}. In \cref{fig:chexmate_comp} (top panel), our cSZ pressure profile is in excellent agreement with that of \citet{opi23} within the uncertainties out to \rtwo. As discussed in Sect.~\ref{sec:densityprof}, our eROSITA density profile of \clthree\ is consistent with the \textit{XMM-Newton} profile (\cref{fig:xmmcomparison}, right panel), except for deviations of up to $\approx$10\% out to 0.8\rfive, which are within the eROSITA--\textit{XMM-Newton} flux cross-calibration limits. These arise from the different density models: the method of \citet{2026A&A...707A..32D} uses the full modified double-$\beta$ model of \citet{2006ApJ...640..691V}, whereas we used its single-$\beta$ version (Eq.~\ref{eq:ghirarmod}). Beyond 0.8\rfive, the two profiles are consistent out to \rfive. Finally, and most importantly, the bottom panel shows that our derived temperature profile is consistent with the \textit{XMM-Newton} 3D temperature profile within $\approx$0.7\rfive, beyond which our profile remains higher but still in agreement within the uncertainties out to \rfive. The other two CHEX-MATE clusters in our sample, \clone\ and \cltwo, are likewise in good agreement with their respective CHEX-MATE pressure profiles out to \rtwo.
\section{Derived quantities at \rtwo}
\begin{table}[h]
\centering
\caption{Hydrostatic and gas masses within \rtwo\ for each cluster in our sample. Uncertainties are the 16th--84th percentile ranges. The last row gives the sample mean and the standard deviation across the clusters.}
\label{tab:masses200}
\setlength{\tabcolsep}{3pt}
\begin{tabular}{lccc}
\hline\hline
Cluster & $M_\mathrm{200}$ & $M_\mathrm{gas,200}$ & $f_\mathrm{gas,200}$ \\
 & [$10^{14}\,M_\odot$] & [$10^{13}\,M_\odot$] & \\
\hline
J023218.3-442048 & $18.36\substack{+6.11\\-5.05}$ & $18.04\substack{+1.41\\-1.30}$ & $0.098\pm0.031$ \\[4pt]
J064529.1-541334 & $12.93\substack{+3.44\\-2.98}$ & $15.54\substack{+0.64\\-0.65}$ & $0.120\pm0.030$ \\[4pt]
J043817.8-541917 & $8.75\substack{+1.82\\-1.89}$  & $13.15\substack{+0.51\\-0.55}$ & $0.150\pm0.032$ \\[4pt]
J063846.8-535831 & $12.34\substack{+3.84\\-3.02}$ & $13.82\substack{+0.82\\-0.92}$ & $0.112\pm0.032$ \\[4pt]
J062849.0-414333 & $4.81\substack{+2.65\\-1.86}$  & $7.14\substack{+0.51\\-0.55}$  & $0.148\pm0.070$ \\[4pt]
J202321.6-553524 & $7.05\substack{+4.02\\-2.84}$  & $10.94\substack{+1.06\\-1.10}$ & $0.155\pm0.077$ \\[4pt]
\hline
Mean & $10.71\pm4.44$ & $13.10\pm3.44$ & $0.131\pm0.022$ \\
\hline
\end{tabular}
\tablefoot{The uncertainty on the mean is the sample standard deviation.}
\end{table}
\section{Profile extraction}
\subsection{X-ray surface brightness}
\label{app:profiles}
 We extracted the profiles using the cleaned TM0 images, $N_\mathrm{H,tot}$ corrected exposure maps, and the PIB maps in the 0.2--2.3\,keV band (Sect.~\ref{sec:erodatareduc}) following the expression:
\begin{equation}
    \label{eq:sbformula}
    S_\text{X} = \frac{\Sigma\,\text{cts}_{\text{photon}}-\Sigma\,\text{cts}_{\text{PIB}}}{\overline{t_{\text{exp}}}\cdot A},
\end{equation}
where $\text{cts}_{\text{photon}}$ and $\text{cts}_{\text{PIB}}$ are the counts within a region in the cleaned image, and the PIB image, respectively, $\overline{t_{\text{exp}}}$ is the average exposure time per pixel, and $A$ is the area of the region in $\text{arcmin}^2$. The statistical uncertainties on $\text{cts}_{\text{photon}}$ and $\text{cts}_{\text{PIB}}$ are taken into account and propagated in quadrature for every radial bin. For each cluster, the surface brightness profile is centered on the X-ray peak that is calculated on the fully-corrected eROSITA images in the 0.2--2.3\,keV band, smoothed with a Gaussian kernel of $\sigma = 6$\,pixels, within an aperture of $R=\ang{;3}$ around the eRASS:1 catalog position. The peak positions are listed in \cref{tab:sample}. We adopted a hybrid radial binning scheme, with linearly spaced bins extending to $\sim$0.8\rfive\ followed by logarithmically spaced bins out to 8\rfive. In addition, we accounted for the PSF induced mixing between adjacent bins in our forward modeling framework (Sect.~\ref{sec:densityrecons}). Point sources were detected by combining the eRASS:1 X-ray source catalog \citep[$\mathcal{L}_\mathrm{det}>6$;][]{2024A&A...682A..34M} with an independent detection using the \texttt{photutils.segmentation}\footnote{\href{https://photutils.readthedocs.io/en/latest/user_guide/segmentation.html}{https://photutils.readthedocs.io/en/latest/user\_guide/segmentation.html}} Python package, applied to the $\sigma = 6$\,pixels Gaussian-smoothed images with a $5\sigma_\mathrm{bkg}$ threshold (median background in $50\times50$ pixel meshes) and a minimum of 50 connected pixels. This yielded no additional point sources. The detected point sources were masked with $60''$ circles (approximately twice the eROSITA PSF HEW), and extended sources with circles of radius equal to their fitted extent. All masks were then inspected visually, enlarging those around bright or extended contaminants and removing those on the cluster emission or its substructures. In particular, the cluster's own catalog entry and the core regions ($r<0.2\,R_{500}$) were not masked.
\subsection{SZ profile}
\label{app:szprofiles}
We extracted the radial profiles from the cleaned 100, 143, and 353\,GHz \textit{Planck} HFI maps out to 5\rfive\ and the 95 and 150\,GHz SPT maps out to 3\rfive, using concentric annuli centered on the X-ray peak of the clusters (\cref{tab:sample}). Within each annulus, we computed the mean signal:
\begin{equation}
\label{eq:szradprof}
    S_{\mathrm{SZ},i}^{\mathrm{obs}} = \frac{1}{N_i}\sum_{p\,\in\,i} S_{\mathrm{SZ},p},
\end{equation}
where $S_{\mathrm{SZ},p}$ is the cleaned SZ map pixel value at pixel $p$ and $N_i$ is the number of unmasked pixels within the $i$th annulus, for each frequency channel. We estimated the covariance matrix ($\mathbf{C_{SZ}}$) using the same annulus geometry and the number of bins recentered on a grid of $100\times100$ cluster-free patches beyond the outer radius of the SZ profile across each frequency map. From these radial profiles at each position, we calculated the empirical covariance of this ensemble jointly across all frequency channels and radial bins. Thus, $\mathbf{C_{SZ}}$ incorporates both bin-to-bin correlations within a channel and cross-frequency correlations between channels. The error bars on each data point in the SZ profile correspond to the square root of the diagonal elements of $\mathbf{C_{SZ}}$.
\section{Temperature profile slope}
\begin{figure}[H]
    \centering
    \includegraphics[width=0.98\linewidth]{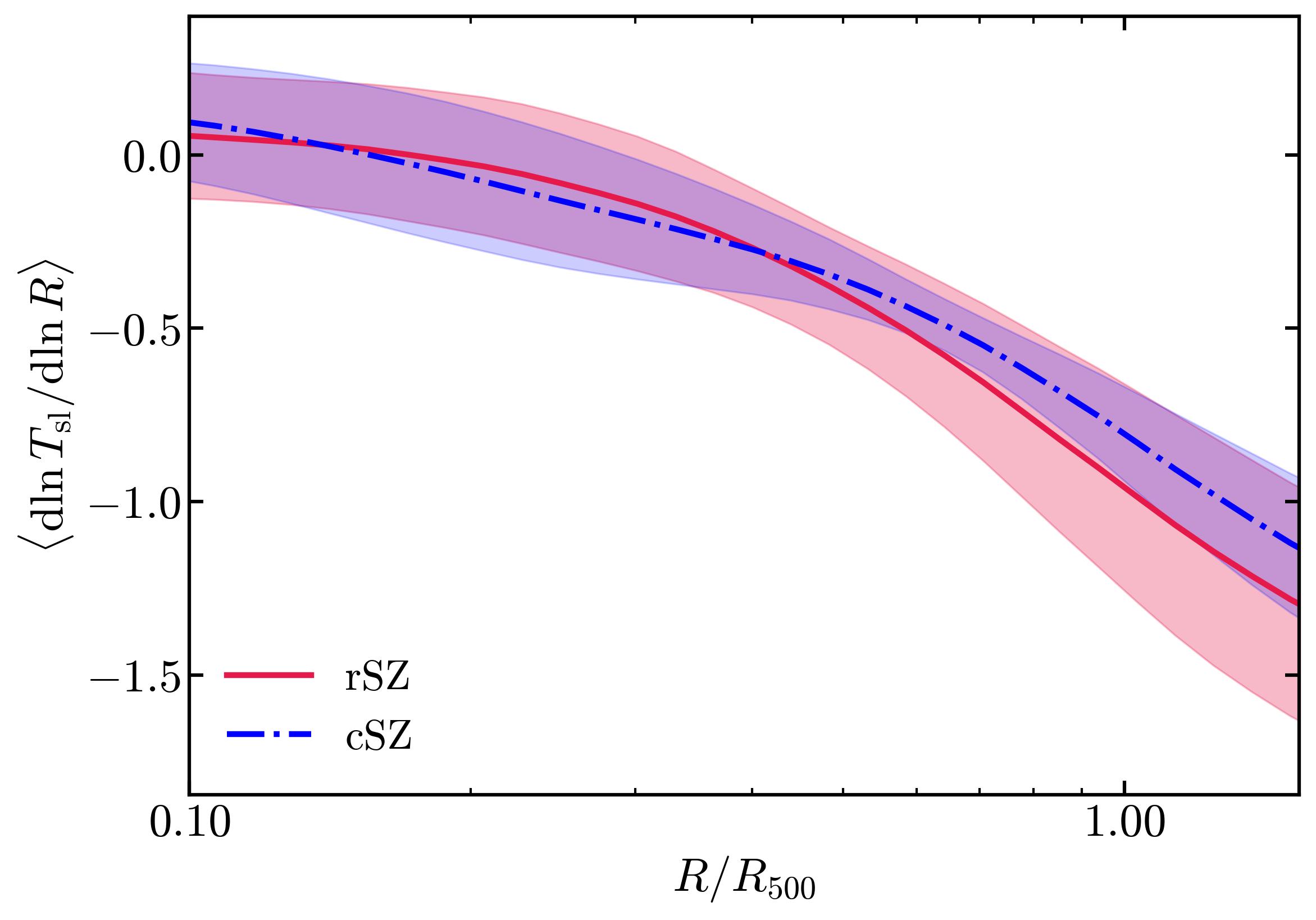}
    \caption{Average logarithmic slope of the projected spectroscopic-like temperature profiles derived from the rSZ (red solid line) and cSZ (blue dash-dotted line) 3D temperature profiles. The shaded regions show the standard deviation.}
    \label{fig:temp_slope_compare}
\end{figure}
\section{X-ray source to PIB counts ratio}
\label{app:src2bkg}
\begin{figure}[h]
    \centering
    \includegraphics[width=1.0\linewidth]{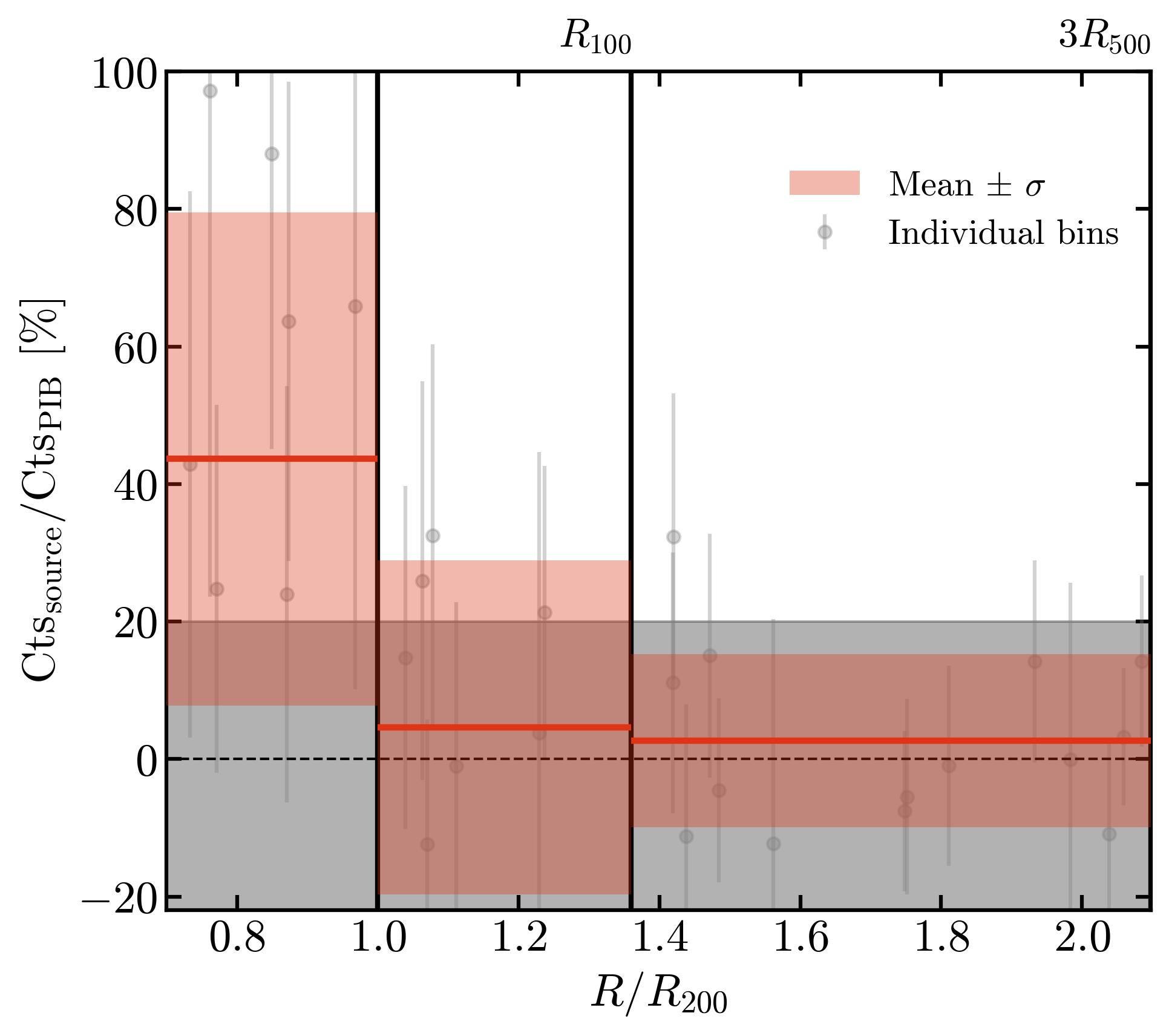}
    \caption{Source-to-PIB counts ratio in the outskirts of our
sample. Grey points show individual surface brightness bins
of all clusters with their $1\sigma$ uncertainties. Red lines
and shaded regions show the sample mean and standard deviation
within each radial range, delimited by the vertical lines at
\rtwo\ and $R_{100}$. The grey shaded region marks ratios
below 20\%.}
    \label{fig:src2bkg}
\end{figure}
For each radial bin $i$ of the X-ray surface brightness profile,
we convert the PIB-subtracted surface brightness
$S_{\mathrm{X},i}$ into source counts by the expression:  
\begin{equation}
\mathrm{Cts}_{\mathrm{source},i} = \left(S_{\mathrm{X},i} - \mathrm{CXB}\right) A_i\, t_i ,
\end{equation}
where CXB is the value from \cref{tab:density_fitparams}, and $A_i$ and $t_i$ are the area and effective exposure time of the bin. We then compare these with the PIB counts in the same bin, $\mathrm{Cts}_{\mathrm{PIB},i}$, through the ratio
$\mathrm{Cts}_{\mathrm{source},i}/\mathrm{Cts}_{\mathrm{PIB},i}$. The uncertainty on the ratio includes the Poisson noise of the total counts in the bin and the uncertainty on $\mathrm{CXB}$. For each cluster, we require this ratio to be $\geq$20\%. As shown in Fig.~\ref{fig:src2bkg}, this condition is met by all clusters
within \rtwo, which we therefore adopt as the outer radius of our density profiles.
\end{appendix}
\end{document}